\documentclass[journal,10pt,twocolumn]{IEEEtran}

\usepackage{amsmath,amssymb,amsthm,mathtools,bm,array,cite,url,xcolor}
\usepackage{booktabs,tabularx}
\usepackage{graphicx}
\usepackage{microtype}
\usepackage[hidelinks,pdfusetitle]{hyperref}

\newtheorem{theorem}{Theorem}
\newtheorem{proposition}{Proposition}
\newtheorem{lemma}{Lemma}
\newtheorem{corollary}{Corollary}
\theoremstyle{remark}
\newtheorem{remark}{Remark}

\DeclareMathOperator{\Cov}{Cov}
\DeclareMathOperator{\Var}{Var}
\DeclareMathOperator{\DKL}{D_{\mathrm{KL}}}
\newcommand{\E}{\mathbb{E}}
\newcommand{\Prob}{\Pr}

\newcommand{\Ind}{\mathbb{I}}

\begin{document}

\title{On the Scheduling Value of Semantic CSI}

\author{Seungwon~Min%
\thanks{Seungwon Min is an independent researcher in the Republic of Korea (e-mail: zions09@naver.com).}}


\maketitle

\begin{abstract}
Isolating genuine channel-to-layout matching from mere scheduling-frequency shifts, this paper establishes the exact information-theoretic and physical-layer laws governing when ultra-low-rate semantic channel state information (CSI) improves deadline-constrained multiuser MIMO and how to carry it over coded uplinks. First, we prove that distributed scheduling gain scales universally as $\Theta(r^{d^\star/2})$ with minimal active ANOVA order $d^\star$---mandating single-terminal concentration ($d^\star=1$) before common CQI and equal-split multi-terminal reporting ($d^\star\ge 2$) afterward---while decoding latency and 3GPP transport-block modularity partition physical carriers into early orthogonal control, unpunctured Walsh overlay, and joint coding. Second, across 24 3GPP TR~38.901 sites and coded fading uplinks, we isolate pure state matching ($43.61$ of $128.04$~bits/frame), verify $\le 10\%$ BLER adaptive power gating (up to $+28.31$~bits/frame) and $+5.3$--$11.4$~pp modular Walsh gains, and show that once 4-bit CQI collapses phase-blind probes $6.2\times$, zero-turnaround 2-bit coherent feedback adds $+24.73\%$ and outperforms sequential cascades at every realistic turnaround ($\tau\ge 0.5$~ms).
\end{abstract}

\begin{IEEEkeywords}
Semantic CSI feedback, multiuser MIMO scheduling, rate--distortion theory, finite-blocklength analysis, non-orthogonal multiple access (NOMA).
\end{IEEEkeywords}

\section{Introduction}
\IEEEPARstart{M}{ultiuser} MIMO (MU-MIMO) scheduling relies on timely base-station (BS) CSI to match spatial layouts, user pairings, and modulation and coding schemes (MCSs) to instantaneous multiuser interference~\cite{ref1,ref2}. In frequency-division duplex (FDD) and mobile links, however, high-resolution CSI feedback consumes scarce uplink resources and adds latency under tight packet deadlines.

Evaluating ultra-low-rate---especially one-bit---CSI feedback also faces a subtle methodological pitfall. A BS can raise downlink payload merely by invoking an aggressive spatial mode (such as four-user multiplexing) more frequently than a conservative baseline. Comparing two schedulers with \emph{identical marginal layout frequencies}---only one observing a pilot-derived report---isolates the pure \emph{scheduling value of CSI}, even when feedback simultaneously shifts mode frequencies or displaces coded uplink data.

\subsection{Related Work}
Our work sits at the intersection of four active research threads in wireless communications and information theory, summarized and contrasted in Table~\ref{tab:lit}.

\subsubsection{Limited-Feedback MU-MIMO}
Quantized feedback and semiorthogonal zero-forcing beamforming (ZFBF) preserve multiuser diversity and asymptotic sum-rate scaling~\cite{ref1,ref3,ref4,ref5,ref2,ref6}. However, these studies target ergodic infinite-blocklength rates without separating marginal mode-frequency shifts from frame-specific state matching under packet deadlines.

\subsubsection{Deep and Task-Oriented CSI Feedback}
Neural CSI compression (e.g., CsiNet~\cite{ref7}) targets normalized mean-squared error (NMSE). Semantic frameworks~\cite{ref8,ref9,ref10} and Concrete Feedback Layers (CFLs)~\cite{ref11,ref12} learn discrete reports end-to-end, yet lack an operational fixed-marginal rate--distortion frontier or multi-terminal decentralization theory.

\subsubsection{Superimposed and NOMA Control Multiplexing}
Power-domain CSI superposition~\cite{ref13,ref14} and 3GPP NR control multiplexing~\cite{ref24} are typically judged by raw report bit error rate (BER) or uplink throughput alone. We prove and verify that raw BER can invert mean joint payload because scheduling error cost is signed and state-dependent, and we establish exact peak-energy, coding-margin, and early-decoding criteria across coded carriers.

\subsubsection{Output-Constrained R--D and FBL Deadline Service}
Output-constrained rate--distortion theory~\cite{ref15,ref16,ref17}, finite-blocklength (FBL) HARQ analysis~\cite{ref18,ref19,ref20}, and recent semantic coding studies~\cite{ref21,ref22,ref23} do not unify fixed-marginal $K$-ary and multi-terminal scheduling frontiers with LDPC-coded uplink carrier regimes under a strict service deadline.

\begin{table*}[!t]
\centering
\caption{Positioning of This Work Relative to Existing CSI Feedback, Scheduling, and Carrier-Multiplexing Literature}
\label{tab:lit}
\footnotesize
\setlength{\tabcolsep}{1.6pt}
\renewcommand{\arraystretch}{1.08}
\begin{tabular}{lcccccc}
\toprule
\textbf{Research Thread} & \textbf{Task-Oriented} & \textbf{Freq.-Matched} & \textbf{\boldmath$K$-ary / Multi-UE} & \textbf{Physical Carrier} & \textbf{FBL Coded} & \textbf{UL+DL Deadline} \\
 & \textbf{CSI Feedback} & \textbf{R--D Frontier} & \textbf{Theory} & \textbf{Boundary Law} & \textbf{Analysis} & \textbf{Accounting} \\
\midrule
Limited-Feedback MU-MIMO~\cite{ref1,ref4,ref5,ref2} & No (Rate/SINR) & No & Partial & No & No & No \\
Deep CSI Compression (CsiNet)~\cite{ref7} & No (NMSE) & No & No & No & No & No \\
Task-Oriented / CFL Feedback~\cite{ref10,ref11} & Yes & No & No & No & No & No \\
Superimposed CSI / NOMA~\cite{ref13,ref14} & Partial & No & No & BER only & No & No \\
Output-Constrained R--D / FBL~\cite{ref16,ref17,ref18,ref19} & N/A & Abstract & Abstract & No & Yes & Partial \\
\textbf{This Work} & \textbf{Yes} & \textbf{Yes} & \textbf{Yes ($\Theta(r^{d^\star/2})$)} & \textbf{Yes (Latency/Peak)} & \textbf{Yes} & \textbf{Yes (6~ms)} \\
\bottomrule
\end{tabular}
\end{table*}

\subsection{Three-Stage Architecture and Contributions}
Rather than treating rate--distortion bounds, legacy CQI, and uplink multiplexing in isolation, we structure the paper around one indivisible chain: \emph{Information-Theoretic Law (What)} $\to$ \emph{Legacy-CQI \& Multiuser Regime (When)} $\to$ \emph{3GPP Modular PHY Feasibility (How)}. Our contributions are fourfold:
\begin{enumerate}
\item \emph{Information-Theoretic Law (What):} We formulate fixed-marginal $K$-layout state matching, derive its exact Gibbs R--D frontier (Theorem~\ref{thm:frontier}) and Sinkhorn solver, and prove a universal square-root small-rate law via a smooth quotient Implicit Function Theorem (Lemma~\ref{lem:sqrtr}).
\item \emph{Legacy-CQI \& Multiuser Regime (When):} We bound decentralization loss (Theorem~\ref{thm:multiterm}), prove single-terminal concentration under main effects ($d^\star=1$, Proposition~\ref{prop:anova}), and establish the universal scaling $\Theta(r^{d^\star/2})$ alongside the exact pure-interaction frontier ($d^\star=U$, Proposition~\ref{prop:xor}).
\item \emph{3GPP Modular PHY Feasibility (How):} We derive exact per-RE peak energies, FBL margins, and signed service bounds (Theorem~\ref{thm:equiv}), the latency--modularity boundary separating early RM(32,8), modular Walsh overlay, and joint coding (Remark~\ref{rem:theta}), and gating bounds (Proposition~\ref{prop:gate}).
\item \emph{Unified End-to-End Coded Verification:} We validate this \emph{What--When--How} chain across 24 3GPP TR~38.901 sites, strict-energy ($E=256$) fading short grants, and physical Four-Q CQI-residual cohorts.
\end{enumerate}

Across our four structured evaluation tiers (summarized in Table~\ref{tab:roadmap}), we isolate $43.61$~bits/frame of pure channel-to-layout state matching out of $128.04$ total gained bits/frame.

We further verify $\le 10\%$ BLER power gating ($+6.64$ to $+28.31$~bits/frame), explain why phase-blind probes collapse after 4-bit CQI whereas simultaneous 2-bit reports add $+24.73\%$ and beat sequential cascades for $\tau\ge 0.5$~ms, and confirm $+5.3$--$11.4$~pp modular Walsh gains in fading.

Section~\ref{sec:model} details the system model and matched-energy carriers. Section~\ref{sec:rd} derives the $K$-ary and multi-terminal R--D frontiers. Section~\ref{sec:phy} analyzes physical carriers and power gating. Section~\ref{sec:eval} reports coded-link evaluations across four tiers, and Section~\ref{sec:conc} concludes (proofs in Appendices~\ref{app:thm2}--\ref{app:thm4}).

\section{System Model and Signal Formulations}
\label{sec:model}
\begin{figure*}[!t]
\centering
\includegraphics[width=\textwidth]{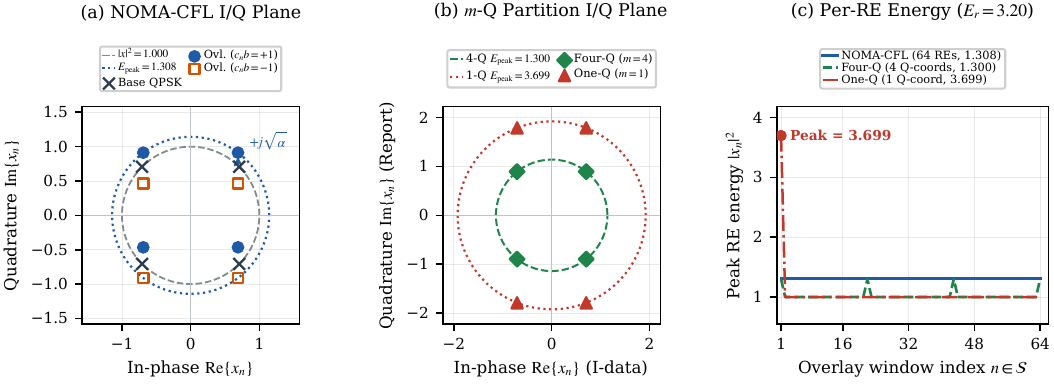}
\caption{Matched-energy carrier constellations and per-RE energy footprint at $\alpha=0.05$ ($N_s=64, E_r=3.20, E_{\mathrm{tot}}=1{,}554$). (a)~NOMA-CFL~\eqref{eq:noma_sym} ($E_{\mathrm{peak},N}=1.308$). (b)~Quadrature partitioning~\eqref{eq:mq_sym}: Four-Q ($1.300$) vs.\ One-Q ($3.699$). (c)~Per-RE energy across the 64-RE overlay window.}
\label{fig:carriers}
\end{figure*}

Table~\ref{tab:params} summarizes all channel, scheduling, and physical-layer parameters of the 24-site coded-link benchmark. Fig.~\ref{fig:carriers} illustrates the matched-energy uplink carrier geometries formalized in Section~\ref{sec:carriers}.

\subsection{Downlink MU-MIMO Channel and \texorpdfstring{$K$}{K}-ary Scheduling Layouts}
Consider a single-cell FDD MU-MIMO system (3GPP Band~n7, $2.53$~GHz uplink, $2.65$~GHz downlink, $15$~kHz subcarrier spacing) in which an $N_t$-port BS ($N_t=64$ dual-polarized $4\times 8$ array) serves $U=4$ mobile terminals ($N_r=2$ receive antennas each) moving at $v=30$~km/h ($f_D\approx 73.6$~Hz). The 12-PRB band ($144$ tones) is partitioned into $F=2$ six-PRB subbands. On subband $f\in\{1,\dots,F\}$ at frame $t$, the downlink channel to terminal $u\in\{1,\dots,U\}$ is drawn from 24 calibrated 3GPP TR~38.901 urban microcell (UMi-NLOS) and macrocell (UMa-NLOS) geometries. Temporal evolution follows $\rho(\Delta t)\approx J_0(2\pi f_D \Delta t)$ over the causal pilot-to-PDSCH lead $\Delta t\in[2.2,3.2]$~ms; let $\mathbf{h}_{u,f}[t]\in\mathbb{C}^{N_t}$ denote the receive-combined effective downlink vector.

At each frame, the BS observes a public state $S$ and selects a downlink layout $a\in\mathcal{A}\triangleq\{0,1,\dots,K-1\}$. In the baseline attribution cohort, $S$ encodes site geometry and buffer backlog without frame-varying CQI; in our CQI-controlled evaluations, $S$ is augmented with real-time 4-bit wideband CQI. An active report selects between a paired two-user-per-subband layout ($a=0$) and a four-user jointly multiplexed layout ($a=1$), while a conservative paired-user fallback ($a=2$) remains available to the public scheduler. Given layout $a$, let $\mathcal{U}_f(a)\subseteq\{1,\dots,U\}$ denote the active user set on subband $f$ and $\mathbf{w}_{u,f}(a)\in\mathbb{C}^{N_t}$ the preset linear precoder paired with preset NR LDPC MCS (8-iteration belief propagation). The post-combining downlink symbol at terminal $u\in\mathcal{U}_f(a)$ is
\begin{equation}
\begin{aligned}
y_{u,f}(a) &= \mathbf{h}_{u,f}^H \mathbf{w}_{u,f}(a) s_{u,f} \\
&\quad + \sum_{j\in\mathcal{U}_f(a)\setminus\{u\}} \mathbf{h}_{u,f}^H \mathbf{w}_{j,f}(a) s_{j,f} + z_{u,f},
\end{aligned}
\label{eq:dl_rx}
\end{equation}
where $s_{u,f}$ has unit variance and $z_{u,f}\sim\mathcal{CN}(0,\sigma_{\mathrm{DL}}^2)$ sets nominal downlink SNR $\gamma_{\mathrm{DL}}=24$~dB. Let $D_a\in[0,D_{\max}]$ denote the counterfactual number of unique downlink payload bits delivered across all $U$ terminals by the deadline $T_{\mathrm{DL}}=6$~ms under layout $a$.

\begin{table}[!t]
\centering
\caption{System Model Notation and 24-Site Coded-Link PHY Parameters}
\label{tab:params}
\footnotesize
\setlength{\tabcolsep}{4pt}
\renewcommand{\arraystretch}{1.06}
\begin{tabular}{>{\raggedright\arraybackslash}p{1.85cm}>{\raggedright\arraybackslash}p{6.20cm}}
\toprule
\textbf{Symbol} & \textbf{Definition and Baseline Value} \\
\midrule
$N_t, N_r, U$ & $64$ BS ports ($4\times 8$ dual-pol), $2$ UE antennas, $4$ active UEs \\
Band / $F$ / $\Delta t$ & Band n7 FDD ($2.53/2.65$~GHz), $15$~kHz SCS, $12$~PRBs ($F=2$ 6-PRB subbands), pilot lead $\Delta t\in[2.2,3.2]$~ms \\
$v, f_D, \gamma_{\mathrm{DL}}$ & $30$~km/h ($f_D\approx 73.6$~Hz), $24$~dB DL SNR (8-iter LDPC) \\
Sites / Frames & $24$ TR~38.901 UMi/UMa-NLOS sites, $96$ frames/cohort \\
$K_{\mathrm{info}}, N_{\mathrm{RE}}$ & $1{,}416$ UL info bits, $1{,}554$ QPSK REs ($R_c=0.4556$, 12-iter Min-Sum BP; $444$ tones, 512-FFT, 3-tap LMMSE CE) \\
$\gamma_{\mathrm{UL}}$ & Baseline perm.\ of $\{9,12,15,18\}$~dB; E2E sweep $[-2,15]$~dB \\
$T_{\mathrm{DL}}, L$ & $6$~ms deadline, $L=2$ UL slots (soft Chase combining) \\
$N_s, \alpha, E_r$ & $64$ overlay REs, $\alpha\in\{0.01,0.03,0.05\}$, $E_r=64\alpha$ \\
$E_{\mathrm{peak}}$ ($5\%$) & NOMA-CFL: $1.308$; Four-Q: $1.300$; One-Q: $3.699$~units \\
\bottomrule
\end{tabular}
\end{table}

\subsection{Local Pilot Features and Concrete Feedback Layer (CFL)}
On each reporting occasion, the designated terminal observes the four effective pilot beams at two pilot times. Let $\mathbf{h}_j$ denote its noisy receive-antenna vector on beam $j$, $\mathbf{d}=\mathbf{h}_u$ its own beam, and $v$ its paired user's beam index. Define total desired power $P=\langle\|\mathbf{d}\|^2\rangle$, beam-$j$ projection $J_j=\langle|\mathbf{d}^H\mathbf{h}_j|^2/(\|\mathbf{d}\|^2+\varepsilon)\rangle$ ($\varepsilon=10^{-12}$), and aggregate leakage $J=\sum_{j\neq u}J_j$, averaging across pilot times and tones, while $\mathbf{d}_0$ and $\mathbf{d}_1$ stack all antennas and tones at the two pilot times. The six strictly local causal features evaluated in the 24-site coded trial are
\begin{align}
x_i &= 10\log_{10}\frac{\langle |\mathbf{d}|^2\rangle_i}{N_0 + \langle \sum_{j\neq u}|\mathbf{h}_j|^2\rangle_i}, \quad i=1,2, \nonumber\\
x_3 &= 10\log_{10}(P+\varepsilon), \qquad x_4 = 10\log_{10}\frac{J+N_0}{P+N_0}, \nonumber\\
x_5 &= 1 - \frac{J_v}{J+\varepsilon}, \qquad x_6 = 1 - \frac{|\mathbf{d}_0^H\mathbf{d}_1|^2}{\|\mathbf{d}_0\|^2\|\mathbf{d}_1\|^2 + 10^{-16}}.
\label{eq:features}
\end{align}
Crucially, \eqref{eq:features} captures beam-power and norm-leakage magnitudes rather than inter-user complex relative phases, distinguishing it from the privileged ZFBF benchmark in Section~\ref{sec:solver} and the coherent DFT projections in Section~\ref{sec:cqi_eval}.

Standardizing this feature vector via development statistics yields $\mathbf{z}$, which drives a site-calibrated linear score plus a shared 16-unit residual network:
\begin{equation}
g_\theta(\mathbf{z};s) = \mathbf{v}_s^T\mathbf{z} + c_s + \mathbf{w}_2^T\tanh(\mathbf{W}_1\mathbf{z}+\mathbf{b}_1) + b_2.
\label{eq:cfl_net}
\end{equation}
Training applies a straight-through binary Concrete relaxation with logistic noise~\cite{ref11,ref12} against the standardized two-layout payload difference minus $4{,}000$ times the block-failure difference. At evaluation, all weights, thresholds $\gamma_s$, reporting terminals, public fallbacks, and activation rates are frozen:
\begin{equation}
b = 2\Ind\{g_\theta(\mathbf{z};s) > \gamma_s\} - 1.
\label{eq:frozen_b}
\end{equation}

\subsection{Uplink Coded Grant and Deadline Accounting}
Each terminal transmits a $K_{\mathrm{info}}=1{,}416$-bit uplink payload encoded via a 5G NR LDPC code~\cite{ref24} of rate $R_c=K_{\mathrm{info}}/(2N_{\mathrm{RE}})\approx 0.4556$ onto $N_{\mathrm{RE}}=1{,}554$ QPSK REs across 444 active tones. The uplink traverses a 3-tap frequency-selective channel ($[0.65,0.25,0.10]$) with comb-2 LMMSE estimation under unit nominal RE energy ($E_{\mathrm{tot}}=N_{\mathrm{RE}}=1{,}554$).

The 6~ms deadline accommodates up to $L=2$ uplink slots per terminal. A slot-1 cyclic redundancy check (CRC) pass admits a fresh $K_{\mathrm{info}}$-bit packet on slot~2, whereas failure triggers soft-LLR Chase retransmission and forfeits the second packet. With fresh-packet BLER $\varepsilon_{\mathrm{UL}}^{(1)}$ and conditional retry BLER $\varepsilon_{\mathrm{UL}}^{(2)}$, expected unique uplink bits delivered over two slots satisfy
\begin{equation}
\E[U] = K_{\mathrm{info}}\,\Phi\big(\varepsilon_{\mathrm{UL}}^{(1)},\varepsilon_{\mathrm{UL}}^{(2)}\big),
\label{eq:ul_exp}
\end{equation}
where the two-slot HARQ delivery factor is
\begin{equation}
\Phi(\varepsilon_1,\varepsilon_2) \triangleq (1-\varepsilon_1)(2-\varepsilon_1) + \varepsilon_1(1-\varepsilon_2).
\label{eq:phi}
\end{equation}

\subsection{Energy-Matched Physical Carriers and Exact Peak Energy}
\label{sec:carriers}
On active reporting frames, the antipodal report bit $b\in\{-1,+1\}$ receives nominal energy $E_r=N_s\alpha$ ($N_s=64$, $\alpha\in\{0.01,0.03,0.05\}$) while strictly conserving total grant energy $\sum_{n=1}^{N_{\mathrm{RE}}}|x_n|^2=E_{\mathrm{tot}}=1{,}554$. By QPSK rotation symmetry, we place the report on the quadrature axis throughout.

\subsubsection{Power-Domain Overlay (NOMA-CFL)}
Across an overlay window $\mathcal{S}\subset\{1,\dots,N_{\mathrm{RE}}\}$ of size $N_s=64$, unit-energy QPSK symbols $s_n=(s_{n,I}+js_{n,Q})/\sqrt{2}$ are superimposed with a balanced Walsh sequence $c_n\in\{\pm 1\}$ carrying $b$:
\begin{equation}
x_{n,N} = \sqrt{1-\alpha}\,s_n + j\sqrt{\alpha}\,c_n b, \quad n\in\mathcal{S}.
\label{eq:noma_sym}
\end{equation}
To conserve exact frame energy, the realized cross-term
\begin{equation}
\Delta E_{\mathrm{cross}} = \sum_{n\in\mathcal{S}}\sqrt{2\alpha(1-\alpha)}\,s_{n,Q}c_n b
\label{eq:cross_e}
\end{equation}
is absorbed across the $N_{\mathrm{RE}}-N_s$ clean REs via $x_{n,N}=\beta_N s_n$, where $\beta_N=[1-\Delta E_{\mathrm{cross}}/(N_{\mathrm{RE}}-N_s)]^{1/2}$. The worst-case instantaneous energy on any overlay RE is
\begin{equation}
E_{\mathrm{peak},N}(\alpha) = \max_{s_{n,Q}c_n b=+1}|x_{n,N}|^2 = 1 + \sqrt{2\alpha(1-\alpha)},
\label{eq:epk_noma}
\end{equation}
giving $1.3082$~units at $\alpha=0.05$ (matching the measured $1.308$).

\subsubsection{Quadrature Partitioning (\texorpdfstring{$m$-Q, $m\in\{1,4\}$}{m-Q})}
On a reserved subset $\mathcal{Q}_m\subset\{1,\dots,N_{\mathrm{RE}}\}$ of size $m$, the $m$ quadrature coordinates carry $b$ at energy $E_r/m$ each while the displaced payload bits are punctured (zero LLR at the LDPC decoder):
\begin{equation}
x_{n,Q} = \frac{\beta_Q(m)}{\sqrt{2}}s_{n,I} + j\sqrt{\frac{E_r}{m}}c_n b, \quad n\in\mathcal{Q}_m.
\label{eq:mq_sym}
\end{equation}
For $n\notin\mathcal{Q}_m$, $x_{n,Q}=\beta_Q(m)s_n$ with clean-data scale $\beta_Q(m)=\sqrt{(N_{\mathrm{RE}}-E_r)/(N_{\mathrm{RE}}-m/2)}$. The exact per-RE peak energy on $n\in\mathcal{Q}_m$ is
\begin{equation}
E_{\mathrm{peak},Q}(m,\alpha) = \frac{N_s\alpha}{m} + \frac{1}{2}\beta_Q^2(m),
\label{eq:epk_mq}
\end{equation}
yielding $1.3001$~units for Four-Q ($m=4$) and $3.6991$~units for One-Q ($m=1$) at $\alpha=0.05$.

\subsubsection{Blind Non-Genie Receiver Parity}
At the BS, the clean-RE demapper uses nominal unit scaling $\hat{\beta}_N=1$ without genie access to $\Delta E_{\mathrm{cross}}$, which perturbs clean-RE power by less than $0.02$~dB. Under two-tier power gating ($\alpha\in\{\alpha_L,\alpha_H\}$), all three carriers apply the identical blind four-hypothesis log-sum-exp detector over $(b,\alpha)$ and compute payload LLRs with an unsubtracted fallback attempt on CRC failure. Whenever the payload CRC passes, the BS re-encodes the decoded bits to evaluate exact four-hypothesis likelihoods and marginalizes over $\alpha$ to decide $\hat{b}\in\{-1,+1\}$.

\section{Generalized \texorpdfstring{$K$}{K}-ary and Multi-Terminal Rate--Distortion Selection Frontier}
\label{sec:rd}
Addressing \emph{What} and \emph{When} in our three-stage chain, we condition on public state $S=s$, map each layout $a\in\mathcal{A}$ to its counterfactual payload $D_a$ and pilot-conditional mean $M_a=\E[D_a\mid X,S=s]$, and hold the layout marginal $\mathbf{p}$ fixed to isolate genuine state matching.

\subsection{Conditional Advantage and \texorpdfstring{$K$}{K}-ary State Matching}
For binary scheduling $\mathcal{A}=\{0,1\}$, let $Z=D_1-D_0$ denote the layout payoff contrast and $M=\E[Z\mid X,S=s]$ its pilot-conditional expectation. Taking action $A\in\{0,1\}$ delivers $D_0+AZ$ under conditional independence $A\perp \mathbf{D}\mid(X,s)$.

\begin{theorem}[Value of a Pilot]
\label{thm:pilot}
In the binary setting $\mathcal{A}=\{0,1\}$, if the terminal knows $s$ and can compute $M$, one noiseless bit achieves the pilot-informed optimum. Its gain over the optimal unconstrained public action is
\begin{equation}
\ell_B(s) = \frac{1}{2}\big(\E_s|M| - |\E_s M|\big).
\label{eq:ell_b}
\end{equation}
\end{theorem}
\begin{IEEEproof}
Selecting $A=1$ iff $M>0$ (pilot) versus $\E_s M>0$ (public) yields gain $\E_s[M]_+ - [\E_s M]_+$, and the identity $[x]_+=(|x|+x)/2$ gives~\eqref{eq:ell_b}. Ties incur zero loss.
\end{IEEEproof}

For arbitrary $K$-ary layouts $\mathcal{A}=\{0,\dots,K-1\}$, stack $\mathbf{D}=(D_0,\dots,D_{K-1})^T$ and $\mathbf{M}=\E[\mathbf{D}\mid X,S=s]\in\mathbb{R}^K$. Fix target marginal $\mathbf{p}=(p_0,\dots,p_{K-1})^T\in\Delta_{K-1}$ with $p_a=\Prob(A=a\mid s)$, and let $A'\sim\mathbf{p}$ be an independent public coin drawn without pilot knowledge.

\begin{proposition}[Generalized $K$-ary State-Matching Identity]
\label{prop:cov}
For any $K$-ary decision rule $A\in\mathcal{A}$ with marginal $\mathbf{p}$ under $S=s$,
\begin{equation}
\begin{aligned}
\E_s[D_A - D_{A'}] &= \sum_{a=0}^{K-1}\Cov\big(\Ind\{A=a\}, D_a\mid s\big) \\
&= \sum_{a=0}^{K-1}\Cov\big(\Ind\{A=a\}, M_a\mid s\big).
\end{aligned}
\label{eq:kary_cov}
\end{equation}
For $K=2$ ($p=p_1$), \eqref{eq:kary_cov} reduces to $\E_s[D_A-D_{A'}]=\Cov(A,Z\mid s)$.
\end{proposition}
\begin{IEEEproof}
Expanding $D_A=\sum_a\Ind\{A=a\}D_a$ and subtracting $\E_s[D_{A'}]=\sum_a p_a\E_s[D_a]$ yields the first equality; conditional independence $A\perp\mathbf{D}\mid(X,s)$ replaces $D_a$ with $M_a$.
\end{IEEEproof}

\subsection{Exact \texorpdfstring{$K$}{K}-ary Rate--Distortion Selection Frontier}
\begin{theorem}[$K$-ary Selection Frontier]
\label{thm:frontier}
For bounded payoffs, fix an interior marginal $\mathbf{p}\in\mathrm{int}(\Delta_{K-1})$ and an information budget $r\in(0,H(\mathbf{p}))$ in nats (or bits with $\log_2$). The supremum state-matching gain over all stochastic kernels $P_{A\mid X,s}$ satisfying $\Prob(A=a\mid s)=p_a$ and $I(X;A\mid S=s)\le r$ is
\begin{align}
V_s(\mathbf{p},r) &= \sup_{\mathbf{k}(\cdot)\in\Delta_{K-1}} \E_s\left[\sum_{a=0}^{K-1}\big(k_a(\mathbf{M})-p_a\big)M_a\right] \label{eq:vs_def}\\
&\;\text{s.t. }\E_s[k_a(\mathbf{M})]=p_a\,\forall a,\;\E_s[\DKL(\mathbf{k}(\mathbf{M})\|\mathbf{p})]\le r. \nonumber
\end{align}
Let $L_0(\mathbf{p})=\E_s[\max_a M_a]-\sum_a p_a\E_s M_a$ be the public coin's regret and $R_s(\eta,\mathbf{p})=\inf I(\mathbf{M};A\mid s)$ over marginal-$\mathbf{p}$ kernels with regret $\E_s[\max_a M_a - M_A]\le\eta$. Then
\begin{equation}
V_s(\mathbf{p},r) = L_0(\mathbf{p}) - \inf\{\eta : R_s(\eta,\mathbf{p})\le r\}.
\label{eq:vs_dual}
\end{equation}
Whenever $V_s(\mathbf{p},r)<V_s(\mathbf{p},\infty)$, the almost surely unique optimal kernel takes the exponential-tilting (Gibbs) form
\begin{equation}
k_a^\star(\mathbf{M}) = \frac{p_a\exp\big((M_a-b_a)/\xi\big)}{\sum_{j=0}^{K-1}p_j\exp\big((M_j-b_j)/\xi\big)}, \quad a\in\mathcal{A},
\label{eq:gibbs}
\end{equation}
where $\xi>0$ and $\mathbf{b}\in\mathbb{R}^K$ (unique up to an additive shift) enforce the information and marginal constraints.
\end{theorem}
\begin{IEEEproof}
See Appendix~\ref{app:thm2}.
\end{IEEEproof}

\begin{remark}[Relation to Classical Rate--Distortion and Novelty]
Exponential tilting~\eqref{eq:gibbs}, Sinkhorn scaling, and the Data Processing Inequality (DPI) are classical tools in output-constrained R--D~\cite{ref16}, entropic optimal transport, and distributed information bottleneck~\cite{ref22}. Our novelty lies in (i)~formulating the fixed-marginal $K$-ary scheduling decomposition over causal $\mathbf{M}$, (ii)~proving the fixed-marginal square-root law via a gauge-fixed quotient Implicit Function Theorem (Lemma~\ref{lem:sqrtr}) and its universal $\Theta(r^{d^\star/2})$ distributed ANOVA generalization (Propositions~\ref{prop:anova}--\ref{prop:xor}), and (iii)~unifying this frontier with I/Q-separated FBL carrier, early-decoding, and HARQ deadline laws.
\end{remark}

In the binary case ($K=2, p=p_1, M=M_1-M_0$), \eqref{eq:gibbs} reduces to the linear log-odds rule
\begin{equation}
\log_2\frac{k}{1-k} = \log_2\frac{p}{1-p} + \frac{M-b}{\xi\ln 2}.
\label{eq:logodds}
\end{equation}
This frontier saturates at $r=H_2(p)$ via the upper-$p$ threshold rule $k^\star=\Ind\{M>c\}$, leaving exact suboptimality gap $\E_s[|M-c||k^\star-k|]$ for any marginal-$p$ kernel $k$. By DPI, any physical transcript $Y$---including implicit power-tier cues---satisfies $\E_s[D_A-D_{A'}]\le V_s(\mathbf{p},I(X;Y\mid s))$.

\subsection{Small-\texorpdfstring{$r$}{r} Expansion and Numerical Solver}
\label{sec:solver}
\begin{lemma}[Concavity, Small-$r$ Square-Root Law, and Saturation]
\label{lem:sqrtr}
Let $\bar{M}_{\mathbf{p}}\triangleq\sum_{j=0}^{K-1}p_j M_j$ and define the effective marginal payoff variance
\begin{equation}
\sigma_{\mathrm{eff}}^2(\mathbf{p}) \triangleq \sum_{a=0}^{K-1} p_a\,\Var_s(M_a - \bar{M}_{\mathbf{p}}).
\label{eq:sigma_eff}
\end{equation}
Then: (1)~$r\mapsto V_s(\mathbf{p},r)$ is continuous, non-decreasing, and concave on $[0,H(\mathbf{p})]$, saturating at $V_s(\mathbf{p},H(\mathbf{p}))=V_s(\mathbf{p},\infty)$; (2)~if $\sigma_{\mathrm{eff}}^2(\mathbf{p})=0$, then $V_s(\mathbf{p},r)\equiv 0$; otherwise, for bounded payoffs ($\|\mathbf{M}\|_\infty\le D_{\max}$) and $\mathbf{p}\in\mathrm{int}(\Delta_{K-1})$, as $r\to 0^+$ (in nats; replace $r$ by $(\ln 2)r_{\mathrm{bit}}$ in bits),
\begin{equation}
V_s(\mathbf{p},r) = \sqrt{2r\,\sigma_{\mathrm{eff}}^2(\mathbf{p})} + O(r).
\label{eq:sqrtr}
\end{equation}
\end{lemma}
\begin{IEEEproof}
See Appendix~\ref{app:lem1}.
\end{IEEEproof}

\begin{figure}[!t]
\noindent\rule{\columnwidth}{0.8pt}\vspace{-2pt}
\footnotesize
\textbf{Algorithm 1:} Dual Sinkhorn / Blahut--Arimoto Solver for $V_s(\mathbf{p},r)$\\[-3pt]
\rule{\columnwidth}{0.4pt}
\textbf{Input:} Empirical payoffs $\{\mathbf{M}^{(i)}\}_{i=1}^N$, target marginal $\mathbf{p}\in\mathrm{int}(\Delta_{K-1})$, temperature $\xi>0$, tolerance $\varepsilon_{\mathrm{tol}}$.\\
1: Initialize dual potentials $u_a^{(0)}\leftarrow 0$ for all $a\in\{0,\dots,K-1\}$.\\
2: \textbf{repeat} ($t=0,1,\dots$)\\
3: \hspace*{1em}Compute $k_a^{(t)}(\mathbf{M}^{(i)})\leftarrow \frac{p_a\exp(M_a^{(i)}/\xi + u_a^{(t)})}{\sum_{j=0}^{K-1}p_j\exp(M_j^{(i)}/\xi + u_j^{(t)})}$ for all $i,a$.\\
4: \hspace*{1em}Evaluate empirical marginal $\hat{p}_a^{(t)}\leftarrow \frac{1}{N}\sum_{i=1}^N k_a^{(t)}(\mathbf{M}^{(i)})$.\\
5: \hspace*{1em}Set $\tilde{u}_a^{(t+1)}\leftarrow u_a^{(t)}+\log(p_a/\hat{p}_a^{(t)})\;\forall a$; shift $u_a^{(t+1)}\leftarrow \tilde{u}_a^{(t+1)}-\tilde{u}_0^{(t+1)}$.\\
6: \textbf{until} $\max_a|\hat{p}_a^{(t)}-p_a|<\varepsilon_{\mathrm{tol}}$.\\
7: Compute $r(\xi)=\frac{1}{N}\sum_i\DKL(\mathbf{k}(\mathbf{M}^{(i)})\|\mathbf{p})$ and $V_s=\frac{1}{N}\sum_{i,a}(k_a-p_a)M_a^{(i)}$.\\
\textbf{Output:} Frontier point $(r(\xi),V_s(\mathbf{p},r(\xi)))$ and optimal kernel $\mathbf{k}^\star$.\\[-4pt]
\rule{\columnwidth}{0.8pt}
\vspace{-6pt}
\end{figure}

\begin{figure*}[!t]
\centering
\includegraphics[width=\textwidth]{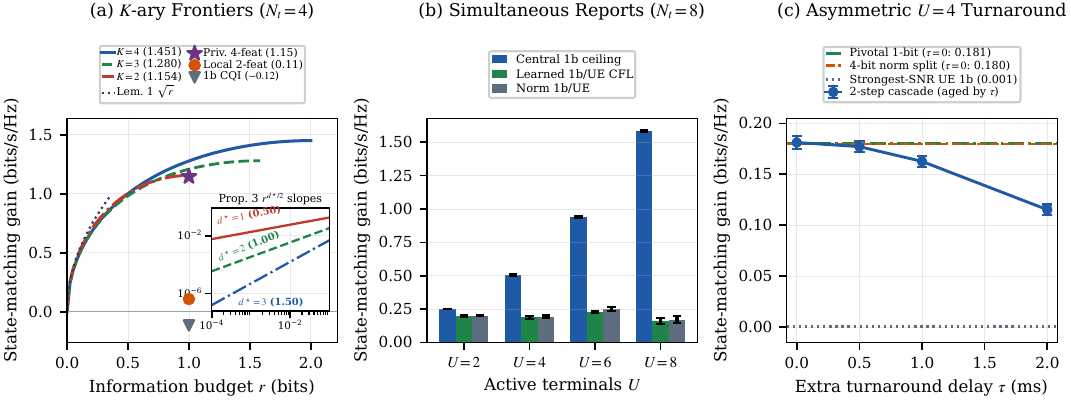}
\caption{Ten-seed Rayleigh ZFBF diagnostics ($95\%$ Student-$t$ CIs, $9$~dof). (a)~$K$-ary frontiers ($N_t=4$), $2\times 2$ feature/model ablation markers at $r=1$~bit, Lemma~\ref{lem:sqrtr} $\sqrt{r}$ tangent, and Proposition~\ref{prop:xor} log--log $r^{d^\star/2}$ inset ($d^\star\in\{1,2,3\}$). (b)~Symmetric multi-terminal 1-bit/UE reports ($N_t=8$). (c)~Asymmetric $U=4$ ($[15,12,8,4]$~dB) sequential turnaround aging ($\tau\in[0,2]$~ms) vs.\ zero-turnaround ($\tau=0$) one-shot baselines.}
\label{fig:frontiers}
\end{figure*}

\begin{remark}
For symmetric binary payoffs $M=\pm g$ at $p=1/2$, \eqref{eq:sigma_eff} gives $\sigma_{\mathrm{eff}}^2=g^2/4$ and $V_s(1/2,r)=g(1/2-e_r)$ with $1-h_2(e_r)=r$, matching~\eqref{eq:sqrtr} as $r\to 0^+$. Crucially, physical report bits differ from realized task information $I(X;A\mid s)$: at $K=2$ and $p=0.5$, a local 1-bit encoder lacking multiuser CSI recovers only $9.4\%$ ($0.108/1.154$) of the centralized 1-bit frontier in Fig.~\ref{fig:frontiers}(a). Operationally, $\sigma_{\mathrm{eff}}^2(\mathbf{p})$ screens which traffic-load operating points justify semantic feedback.
\end{remark}

Given empirical payoff draws $\{\mathbf{M}^{(i)}\}_{i=1}^N$, Algorithm~1 traces $(r(\xi),V_s(\mathbf{p},r(\xi)))$ in $O(NK)$ operations per iteration via Sinkhorn--Knopp Bregman projections. Because the Gibbs kernel entries are strictly positive for interior $\mathbf{p}$, the gauge-shifted update converges geometrically in Hilbert's projective metric ($32$ iterations to tolerance $10^{-12}$ at $N=5{,}000,K=3$).

\emph{Controlled feature ablation:} Fig.~\ref{fig:frontiers}(a) evaluates 10 independent seeds ($3{,}000$ training and $3{,}000$ test draws per seed). Centralized saturation gains for $K=2,3,4$ reach $1.154$, $1.280$, and $1.451$~bits/s/Hz. Fitting the $K-1$ dual potentials on the training split and evaluating on held-out test draws shifts the frontier by at most $0.0014$~bits/s/Hz at $K=2$ ($0.014$ at $K=4$), ruling out finite-sample plug-in bias. At $K=2$, naive 1-bit CQI yields $-0.116$~bits/s/Hz because high single-user norm favors exclusive service over 4-user ZFBF, while local 2-feature linear, cubic, and CFL encoders yield $0.111$, $0.105$, and $0.108$~bits/s/Hz. Supplying privileged layout-specific ZFBF SINRs lifts all three encoder classes to $1.148$, $1.152$, and $1.145$~bits/s/Hz, confirming that multiuser observability---not neural complexity---governs state-matching recovery.

\subsection{Multi-Terminal Distributed Semantic Feedback}
Suppose $U$ terminals observe local pilots $X_1,\dots,X_U$ and send rate-limited reports $B_u$ satisfying $I(X_u;B_u\mid S=s)\le r_u$ with independent local randomness, so $B_u\perp(X_{-u},B_{-u})\mid(X_u,s)$. The BS applies a marginal-$\mathbf{p}$ fusion rule $A=\psi(B_1,\dots,B_U,s)$ against the joint payoff vector $\mathbf{M}_{\mathrm{all}}\triangleq\E[\mathbf{D}\mid X_1,\dots,X_U,S=s]$.

\begin{theorem}[Multi-Terminal Bound and Price of Decentralization]
\label{thm:multiterm}
For arbitrary $K$-ary scheduling and possibly correlated pilots, any feasible distributed policy $\mathbf{B}=(B_1,\dots,B_U)$ with marginal $\mathbf{p}$ satisfies
\begin{equation}
\E_s[D_A - D_{A'}] \le V_s\Big(\mathbf{p},\,\min\big\{H(\mathbf{p}),\textstyle\sum_{u=1}^U r_u - I_{\mathrm{red}}(\mathbf{B};s)\big\}\Big),
\label{eq:mt_bound}
\end{equation}
where $I_{\mathrm{red}}(\mathbf{B};s)\triangleq\sum_{u=1}^U I(B_u;B_{<u}\mid s)\ge 0$ vanishes under conditional pilot independence. Letting $V_s^{\mathrm{dist}}(\mathbf{p},\mathbf{r})$ denote the supremum over feasible distributed policies defines the nonnegative price of decentralization:
\begin{equation}
\Delta_{\mathrm{dec}}(\mathbf{p},\mathbf{r}) \triangleq V_s\big(\mathbf{p},\min\{H(\mathbf{p}),\textstyle\sum_u r_u\}\big) - V_s^{\mathrm{dist}}(\mathbf{p},\mathbf{r}) \ge 0.
\label{eq:delta_dec}
\end{equation}
\end{theorem}
\begin{IEEEproof}
See Appendix~\ref{app:lem1}.
\end{IEEEproof}

\begin{corollary}[Decision-Kernel Condition for Decentralization Loss]
Under conditional independence of $(X_1,\dots,X_U)$ given $S=s$, strict loss $\Delta_{\mathrm{dec}}(\mathbf{p},\mathbf{r})>0$ holds whenever the weak closure of feasible distributed kernels is disjoint from the optimal centralized kernel set at $r_{\mathrm{tot}}=\min\{H(\mathbf{p}),\sum_u r_u\}$.
\end{corollary}

To characterize how distributed value scales with feedback rate, decompose the centered binary payoff under conditionally independent pilots $(X_1,\dots,X_U)$ into orthogonal Hoeffding/ANOVA components:
\begin{equation}
M(X) - \E_s[M] = \sum_{u=1}^U f_u(X_u) + \sum_{|T|\ge 2} f_T(X_T),
\label{eq:anova_decomp}
\end{equation}
where $f_u(X_u)\triangleq\E_s[M\mid X_u,s]-\E_s[M]$ is terminal $u$'s main effect and $\sigma_{\mathrm{eff},u}^2(p)\triangleq p(1-p)\Var_s(f_u(X_u))$ is its effective main-effect variance.

\begin{proposition}[Distributed ANOVA-Order Law and Pivotal-UE Selection]
\label{prop:anova}
Under conditionally independent pilots given $S=s$, bounded binary payoff $M(X)$, and interior marginal $p\in(0,1)$, any distributed rate split $r_u=\lambda_u r$ ($\lambda_u\ge 0,\sum_u\lambda_u=1$) satisfies, as $r\to 0^+$ (in nats),
\begin{equation}
V_s^{\mathrm{dist}}(p,\mathbf{r}) \le \sqrt{2r\sum_{u=1}^U \lambda_u\,\sigma_{\mathrm{eff},u}^2(p)} + o(\sqrt{r}).
\label{eq:anova_ub}
\end{equation}
Optimizing over the simplex yields the exact small-rate limit
\begin{equation}
\max_{\sum_{u=1}^U r_u = r} V_s^{\mathrm{dist}}(p,\mathbf{r}) = \sqrt{2r\max_{1\le u\le U}\sigma_{\mathrm{eff},u}^2(p)} + o(\sqrt{r}),
\label{eq:pivotal_opt}
\end{equation}
achieved by concentrating the entire budget on a single pivotal terminal $u^\star=\arg\max_u\sigma_{\mathrm{eff},u}^2(p)$.
\end{proposition}
\begin{IEEEproof}
See Appendix~\ref{app:lem1}.
\end{IEEEproof}

Proposition~\ref{prop:anova} shows that pairwise and higher-order interactions ($|T|\ge 2$) enter at order $O(r)$ or higher, capping the symmetric $U$-user distributed-to-centralized leading ratio at $1/\sqrt{U}$. When public CQI or layout symmetry removes all lower-order terms below order $d^\star$, the following universal scaling law governs distributed feedback.

\begin{proposition}[Universal $r^{d^\star/2}$ Distributed Scaling Law and Pure-Interaction Frontier]
\label{prop:xor}
(a)~\emph{Universal ANOVA-Order Law:} Under conditionally independent $(X_1,\dots,X_U)$ given $S=s$, interior marginal $p\in(0,1)$, and bounded binary payoff $M$ with minimal active ANOVA order $d^\star\triangleq\min\{|T|\ge 1:\Var_s(f_T)>0\}\in\{1,\dots,U\}$,
\begin{equation}
\max_{\sum_{u=1}^U r_u \le r} V_s^{\mathrm{dist}}(p,\mathbf{r}) = \Theta\!\left(r^{d^\star/2}\right) \quad \text{as } r\to 0^+,
\label{eq:univ_dstar}
\end{equation}
achieved in exponent by splitting $r_u=r/d^\star$ equally across an active minimal subset $|T^\star|=d^\star$.
(b)~\emph{Exact Pure-Interaction Frontier:} For uniform signs $X_1,\dots,X_U\in\{-1,+1\}$ and parity payoff $M=g\prod_{u=1}^U X_u$ ($d^\star=U, p=1/2$) with bit budgets $r_u\in[0,1]$,
\begin{equation}
V^{\mathrm{dist}}(1/2,\mathbf{r}) = \frac{g}{2}\prod_{u=1}^U\rho(r_u),\quad \rho(r)=1-2h_2^{-1}(1-r),
\label{eq:xor_front}
\end{equation}
which is uniquely maximized under $\sum_{u=1}^U r_u\le r$ by equal splitting $r_u=r/U$, scaling as $\frac{g}{2}(2\ln(2)\,r/U)^{U/2}$ versus the centralized value $\frac{g}{2}\rho(r)$.
\end{proposition}
\begin{IEEEproof}
See Appendix~\ref{app:lem1}; exact numerical evaluation for $d^\star\in\{1,2,3\}$ in Fig.~\ref{fig:frontiers}(a) confirms log--log slopes $0.4999$, $0.9999$, and $1.4999$.
\end{IEEEproof}

\emph{Distributed reports and turnaround crossover:} In symmetric $N_t=8$ tests ($4{,}000$ draws/seed, Fig.~\ref{fig:frontiers}(b)), learned and norm-threshold 1-bit/UE rules achieve $0.187$ and $0.194$~bits/s/Hz at $U=4$ versus the $0.507$ centralized ceiling. In the asymmetric $U=4$ cohort ($[15,12,8,4]$~dB, Fig.~\ref{fig:frontiers}(c)), the two always-scheduled strong users carry $0\%$ main-effect variance, the two candidate edge users carry $14.0\%$ and $9.4\%$ ($d^\star=1$), and cross-user interactions carry $76.6\%$. Allocating 1~bit to the strongest-SNR user thus yields $0.0005$~bits/s/Hz, whereas targeting the pivotal candidate user ($u^\star=2$) achieves $0.181$~bits/s/Hz---matching a 4-bit equal-split norm baseline ($0.180$~bits/s/Hz) at one-quarter the budget. Because $d^\star=1$ main effects are captured at zero extra delay ($\tau=0$), a sequential 2-step cascade adds just $+0.0015$~bits/s/Hz at $\tau=0$ ($95\%$ CI $[-0.0035,0.0066]$) and drops to $0.177$, $0.163$, and $0.115$~bits/s/Hz as round-trip turnaround $\tau\in\{0.5,1.0,2.0\}$~ms ages the channel at $30$~km/h, underperforming one-shot $\tau=0$ reporting for every $\tau\ge 0.5$~ms.

\section{Physical Carrier Analysis}
\label{sec:phy}
Addressing \emph{How} in our three-stage chain, we now transport semantic bits over peak-capped coded grants by separating orthogonal control, Walsh overlay, and joint coding via coding margin and decoding latency.

\subsection{Price of Exclusive Ownership in an Uncoded Two-Use Model}
Consider two noiseless real channel uses (each supporting up to four amplitudes under peak energy $E$) where $j\in\{0,1,2\}$ uses survive with probability $p_j$. The BS requires both the scheduling sign $B=\Ind\{M>0\}$ (missing risk $\ell_B(s)$ from~\eqref{eq:ell_b}) and a fair payload bit $D\in\{-1,+1\}$ (missing risk $\ell_D=u/2$).

\begin{proposition}[Exclusive-Use Price]
\label{prop:excl}
Comparing adaptive exclusive ownership against 4-PAM superposition $\sqrt{E}(\kappa D+2B-1)/(\kappa+1)$ ($\kappa>1$) yields optimal additive risks
\begin{align}
R_{\mathrm{joint}}^\star &= p_0(\ell_D + \ell_B), \label{eq:r_joint}\\
R_{\mathrm{excl}}^\star - R_{\mathrm{joint}}^\star &= p_1\min(\ell_D, \ell_B). \label{eq:r_excl_gap}
\end{align}
\end{proposition}
\begin{IEEEproof}
Zero survivors lose both bits, incurring $p_0(\ell_D+\ell_B)$. Under a single surviving channel use, exclusive ownership loses at least the lower-risk source ($p_1\min(\ell_D,\ell_B)$), whereas a single 4-PAM symbol recovers both $(D,B)$ error-free.
\end{IEEEproof}

\subsection{Finite-Blocklength Normal Approximation for Coded Grants}
For an LDPC-coded grant mapping $K_{\mathrm{info}}$ bits across $2N_{\mathrm{RE}}$ real QPSK coordinates, let $C_Q(\gamma)$ and $V_Q(\gamma)$ denote the binary-input AWGN capacity and channel dispersion per real dimension at SNR $\gamma$:
\begin{align}
C_Q(\gamma) &= 1 - \E_Z\!\left[\log_2\big(1+e^{-2\gamma-2\sqrt{\gamma}Z}\big)\right], \nonumber\\
V_Q(\gamma) &= \Var_Z\big(i(\gamma;Z)\big),
\label{eq:cq_vq}
\end{align}
where $Z\sim\mathcal{N}(0,1)$ and $i(\gamma;Z)=1-\log_2(1+e^{-2\gamma-2\sqrt{\gamma}Z})$.

\begin{proposition}[FBL Uplink BLER for Matched Physical Carriers]
\label{prop:fbl}
For an $(N_{\mathrm{RE}},K_{\mathrm{info}})$ QPSK grant of nominal rate $R_c=K_{\mathrm{info}}/(2N_{\mathrm{RE}})$ at uplink SNR $\gamma_{\mathrm{UL}}$ and report energy $E_r=N_s\alpha$:
\begin{enumerate}
\item \textbf{Power-Domain Overlay (NOMA-CFL):} Quadrature overlay across $N_s$ REs leaves $N_s$ overlay I-coordinates at $\gamma_{I,N}=(1-\alpha)\gamma_{\mathrm{UL}}$, $N_s$ overlay Q-coordinates at Gaussian-surrogate SINR $\gamma_{Q,N}=(1-\alpha)\gamma_{\mathrm{UL}}/(1+2\alpha\gamma_{\mathrm{UL}})$, and $2(N_{\mathrm{RE}}-N_s)$ clean coordinates at $\gamma_{\mathrm{UL}}$. Under the Polyanskiy--Poor--Verd\'{u} parallel-channel normal approximation~\cite{ref18},
\begin{equation}
\varepsilon_{\mathrm{UL},N}^{(1)} \approx Q\!\left(\frac{\bar{C}_N - R_c}{\sqrt{\bar{V}_N/(2N_{\mathrm{RE}})}}\right),
\label{eq:fbl_noma}
\end{equation}
where $\bar{C}_N$ and $\bar{V}_N$ average $C_Q$ and $V_Q$ across the three coordinate groups in proportions $\frac{N_s}{2N_{\mathrm{RE}}}$, $\frac{N_s}{2N_{\mathrm{RE}}}$, and $1-\frac{N_s}{N_{\mathrm{RE}}}$.
\item \textbf{Quadrature Partitioning ($m$-Q):} Puncturing $m$ real quadrature coordinates leaves $2N_{\mathrm{RE}}-m$ data coordinates at inflated rate $R_{c,\mathrm{eff}}(m)=\frac{2N_{\mathrm{RE}}}{2N_{\mathrm{RE}}-m}R_c$ and rescaled SNR $\gamma_{d,Q}(m)=\beta_Q^2(m)\gamma_{\mathrm{UL}}$, giving
\begin{equation}
\varepsilon_{\mathrm{UL},Q}^{(1)}(m) \approx Q\!\left(\frac{C_Q(\gamma_{d,Q}(m)) - R_{c,\mathrm{eff}}(m)}{\sqrt{V_Q(\gamma_{d,Q}(m))/(2N_{\mathrm{RE}}-m)}}\right).
\label{eq:fbl_mq}
\end{equation}
\end{enumerate}
\end{proposition}

\begin{figure*}[!t]
\centering
\includegraphics[width=\textwidth]{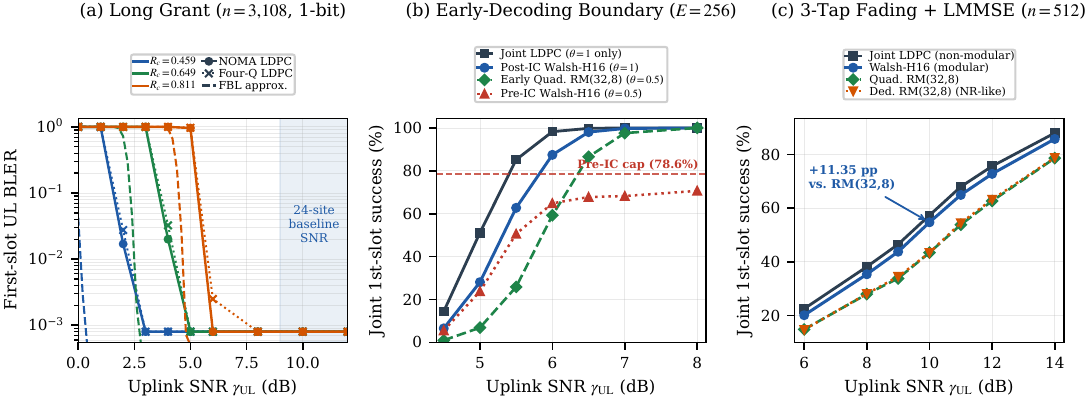}
\caption{Physical carrier boundary diagnostics ($2{,}000$ paired blocks/point). (a)~Long grant ($n=3{,}108$, 1-bit): binary-input FBL normal approximation (dashed) vs.\ standalone NR LDPC for NOMA-CFL (solid circles) and Four-Q (dotted crosses). (b)~Strict-energy ($E=256$) AWGN early-decoding boundary ($n=512, k=396, B=8, E_r=12.8$): non-modular Joint LDPC ($\theta=1$), modular post-IC Walsh-H16 ($\theta=1$), early Quad.\ RM(32,8) ($\theta=0.5$), and pre-IC Walsh-H16 ($\theta=0.5$, analytical cap $78.6\%$). (c)~Strict-energy 3-tap Rayleigh fading with noisy comb-2 LMMSE estimation ($n=512$, 8-bit report).}
\label{fig:fbl}
\end{figure*}

\subsection{Carrier Service Difference and FBL Margins}
Suppose carriers $N$ (NOMA-CFL) and $Q$ ($m$-Q) transport the same report schedule, producing actions $A_i$, unique uplink payloads $U_i$, and joint deadline services $J_i=D_0+A_i Z+U_i$. Writing $\delta A=A_N-A_Q$ and $\delta U=U_N-U_Q$ gives the exact paired identities
\begin{align}
\E[J_N - J_Q] &= \E[\delta A\,Z] + \E[\delta U], \label{eq:signed_diff}\\
|\E[J_N - J_Q]| &\le \E\big[|Z|\Ind\{A_N\neq A_Q\}\big] + \E|\delta U|. \label{eq:abs_diff}
\end{align}

\begin{theorem}[Service Difference and Coding Margins]
\label{thm:equiv}
Assume $(A_N,A_Q)\perp Z\mid(X,s)$ and that the designated reporting terminal $u^\star$ embeds the report on its uplink grant (summing over reporting terminals if multiple users report). Let $\Phi_i=\Phi(\varepsilon_{\mathrm{UL},i}^{(1)},\varepsilon_{\mathrm{UL},i}^{(2)})$.
(a)~\emph{Exact Service Bound:} Under~\eqref{eq:signed_diff},
\begin{equation}
\begin{aligned}
\big|\E_s[J_N - J_Q]\big| &\le \E_s\big[|M|\Prob(A_N\neq A_Q\mid X,s)\big] \\
&\quad + K_{\mathrm{info}}\big|\Phi_N - \Phi_Q\big|.
\end{aligned}
\label{eq:thm4_bound}
\end{equation}
Whenever $\varepsilon_{\mathrm{UL},N}^{(1)},\varepsilon_{\mathrm{UL},Q}^{(1)}\le\eta$ for $\eta\in(0,1/2]$, for any $\varepsilon_{\mathrm{UL},i}^{(2)}\in[0,1]$,
\begin{equation}
\big|\Phi_N - \Phi_Q\big| \le 3\eta - \eta^2,
\label{eq:phi_gap}
\end{equation}
tightening to $2\eta+(C-1)\eta^2$ when $\varepsilon_{\mathrm{UL},i}^{(2)}\le C\eta$ ($C\ge 1$).
(b)~\emph{FBL Margin Criteria:} With $z_\eta=Q^{-1}(\eta)$ and per-RE peak cap $E_{\max}$, both carriers satisfy surrogate $\hat{\varepsilon}_{\mathrm{UL},i}^{(1)}\le\eta$ and peak compliance whenever $E_{\mathrm{peak},i}\le E_{\max}$ and
\begin{align}
\bar{C}_N - R_c &\ge z_\eta\sqrt{\frac{\bar{V}_N}{2N_{\mathrm{RE}}}}, \nonumber\\
C_Q(\gamma_{d,Q}(m)) - R_{c,\mathrm{eff}}(m) &\ge z_\eta\sqrt{\frac{V_Q(\gamma_{d,Q}(m))}{2N_{\mathrm{RE}}-m}}.
\label{eq:fbl_margins}
\end{align}
On short high-rate grants, peak caps force orthogonal schemes to puncture $m\ge N_s\alpha/(E_{\max}-\frac{1}{2}\beta_Q^2)$ coordinates, inflating $R_{c,\mathrm{eff}}(m)$ toward $1$ while overlay preserves $R_c$.
\end{theorem}
\begin{IEEEproof}
See Appendix~\ref{app:thm4}.
\end{IEEEproof}

\begin{remark}[Scope of the FBL Surrogate]
Condition~\eqref{eq:fbl_margins} invokes a Gaussian interference surrogate on the overlay axis and a finite-length normal approximation; it neither predicts the exact iterative BP waterfall ($1.9$~dB offset at $R_c=0.459$ in Fig.~\ref{fig:fbl}(a)) nor models CRC-aided interference cancellation.
\end{remark}

\begin{remark}[Asymmetric-Latency and Protocol-Modularity Boundary]
\label{rem:theta}
Suppose a $B$-bit report must be decoded within the first $\theta N_{\mathrm{RE}}$ REs ($\theta\in(0,1]$). Three physical operating regimes emerge in Fig.~\ref{fig:fbl}(b)--(c):
\begin{enumerate}
\item \emph{Strict Early Decoding ($\theta<1$):} Full-grant payload IC is unavailable, so pre-IC Walsh despreading faces an uncoded payload-interference floor:
\begin{equation}
\mathrm{SINR}_{\mathrm{pre}} = \frac{2E_b\gamma_{\mathrm{UL}}}{1+(1-\alpha)\gamma_{\mathrm{UL}}} \xrightarrow{\gamma_{\mathrm{UL}}\to\infty} \frac{2E_b}{1-\alpha}.
\label{eq:pre_ic_floor}
\end{equation}
At $E_b=1.6$ and $\alpha=0.10$, \eqref{eq:pre_ic_floor} caps 8-bit pre-IC success at $[1-Q(\sqrt{2E_b/(1-\alpha)})]^8=78.59\%$, allowing interference-free early orthogonal RM(32,8) to dominate above $6.1$~dB.
\item \emph{Modular Post-IC Decoding ($\theta=1$, Pre-Encoded UL-SCH):} In 3GPP NR PUSCH architectures (TS~38.212 Sec.~6.2.7~\cite{ref24}) and O-RAN L2/L1 splits, the MAC transport block is CRC-attached and LDPC-encoded before late UCI arrives. Re-encoding L2 data and L1 CSI into a joint LDPC codeword is prohibited, forcing NR to puncture or rate-match REs around separately coded UCI. On peak-capped short grants, modular post-IC Walsh-H16 avoids puncturing inflation and beats coded RM(32,8) controls by up to $+28.2$~pp in AWGN and $+5.30$--$11.35$~pp in 3-tap fading.
\item \emph{Cross-Layer Joint Coding ($\theta=1$, Unified Stack):} Where payload and CSI arrive simultaneously at a joint encoder, a single $(512,404)$ LDPC code gains an extra $2.20$--$3.05$~pp over Walsh-H16 in fading.
\end{enumerate}
\end{remark}

If carrier actions remain correlated with $Z$ given $(X,s)$, the exact identity~\eqref{eq:signed_diff} adds the conditional covariance residual
\begin{equation}
\E_s[\Cov(A_N-A_Q,Z\mid X,s)]
\label{eq:carrier_residual}
\end{equation}
to the downlink term of~\eqref{eq:thm4_bound}, bounded in magnitude by $\E_s\sqrt{\Prob(A_N\ne A_Q\mid X,s)\Var(Z\mid X,s)}$.

\subsection{Necessary and Sufficient Criterion for Adaptive Power Gating}
Let $H$ and $L$ denote high and low report power tiers ($\alpha_H>\alpha_L$) under a fixed blind receiver. Conditioned on $c=(s,\mathrm{active})$, the net service advantage of assigning high report power is
\begin{equation}
d(X) = \E\big[(A_H - A_L)Z + U_H - U_L \mid X, s, \mathrm{active}\big].
\label{eq:dx}
\end{equation}
For any quota-$q$ gating rule $g(X)\in[0,1]$ satisfying $\E_c[g(X)]=q$,
\begin{equation}
\E_c[J_g] - (1-q)\E_c[J_L] - q\E_c[J_H] = \Cov_c(g,d).
\label{eq:gate_cov}
\end{equation}

\begin{proposition}[Adaptive Power-Gating Gain Bounds]
\label{prop:gate}
Under $(A_H,A_L)\perp Z\mid(X,s,\mathrm{active})$, let $p_{\mathrm{flip}}(X)\triangleq\Prob(A_H\neq A_L\mid X,s,\mathrm{active})$ and $\delta_U(X)\triangleq\E[U_H-U_L\mid X,s,\mathrm{active}]$. For any quota-$q$ gate $g(X)\in[0,1]$ ($0<q<1$),
\begin{equation}
\begin{aligned}
\Cov_c\big(g(X),d(X)\big) &\le \min\Big\{\sqrt{q(1-q)\Var_c(d(X))}, \\
&\quad \max(q,1-q)\big(\E_c[|M|p_{\mathrm{flip}}(X)] \\
&\qquad + \E_c[|\delta_U(X)|]\big)\Big\}.
\end{aligned}
\label{eq:prop6}
\end{equation}
An upper-$q$ threshold rule on $d(X)$ maximizes~\eqref{eq:gate_cov}, achieving strictly positive gain if and only if $d(X)$ is nonconstant almost surely.
\end{proposition}
\begin{IEEEproof}
See Appendix~\ref{app:thm4}.
\end{IEEEproof}

\section{Matched Coded-Link Evaluation and Empirical Accounting}
\label{sec:eval}
Table~\ref{tab:roadmap} maps our four evaluation tiers onto the \emph{Information-Theoretic Law (What)} $\to$ \emph{Legacy-CQI \& Multiuser Regime (When)} $\to$ \emph{3GPP Modular PHY Feasibility (How)} chain, detailing each tier's channel, coding protocol, and verified law.

\begin{table*}[!t]
\centering
\caption{Structured Overview of Experimental Cohorts Along the What $\to$ When $\to$ How Deductive Chain}
\label{tab:roadmap}
\footnotesize
\setlength{\tabcolsep}{4.8pt}
\renewcommand{\arraystretch}{1.08}
\begin{tabular}{p{3.35cm}p{4.25cm}p{4.0cm}p{4.8cm}}
\toprule
\textbf{Evaluation Tier (Stage)} & \textbf{Channel \& PHY Configuration} & \textbf{Sample Size \& Protocol} & \textbf{Theoretical Law Verified} \\
\midrule
Tier 1 (\emph{What / When}): R--D \& ANOVA & Rayleigh ZFBF ($N_t\in\{4,8\}, U\in\{2..8\}$) & $10$~seeds $\times 3{,}000$--$4{,}000$ test draws & Thms.~\ref{thm:frontier}--\ref{thm:multiterm}, Lem.~\ref{lem:sqrtr}, Props.~\ref{prop:anova}--\ref{prop:xor} (Fig.~\ref{fig:frontiers}) \\
Tier 2 (\emph{What / How}): 24-Site NR Trial & TR~38.901 UMi/UMa ($N_t=64$, Band n7, $6$~ms) & $24$~sites $\times 96$~frames (paired $t$, $23$~dof) & Prop.~\ref{prop:cov}, Eq.~\eqref{eq:signed_diff}, Prop.~\ref{prop:gate} link-adapted gating (Figs.~\ref{fig:site24},~\ref{fig:regimes}(b)) \\
Tier 3 (\emph{How}): Strict-Energy Crossover & 5G QC-LDPC ($n=3{,}108$ 1-bit \& $n=512$ 8-bit, $E=256$) & $2{,}000$ paired blocks/SNR (AWGN \& 3-tap LMMSE fading) & Prop.~\ref{prop:fbl}, Thm.~\ref{thm:equiv}, Rem.~\ref{rem:theta} $\theta$-boundary (Fig.~\ref{fig:fbl}) \\
Tier 4 (\emph{When / How}): Four-Q Over CQI & Rician $K\in\{10,5,2,0\}$ ($n=1{,}008$ QC-LDPC Chase-HARQ) & $10$~seeds $\times 300$ test frames/seed ($p=0.5$) & 4b CQI + physical 12/2~dB UL report \& turnaround crossover (Fig.~\ref{fig:regimes}(a)) \\
\bottomrule
\end{tabular}
\end{table*}

\subsection{24-Site Experimental Protocol and Paired Design}
Each of the 24 calibrated TR~38.901 urban sites (sites $448$--$471$: 12 UMi-NLOS and 12 UMa-NLOS) supplies 96 paired frames per cohort under Table~\ref{tab:params}.
\begin{enumerate}
\item \emph{Attribution Cohort:} Applies an on/off $3\%$ overlay ($\alpha=0.03$) with full backlog and site-fixed public state $S=s$, isolating mode-frequency shift from frame-specific state matching via Proposition~\ref{prop:cov} (alongside causal 4-bit wideband CQI replays on the same geometries).
\item \emph{Fresh-Waveform Carrier \& Power-Gating Cohort:} Draws fresh pilot phases, multipath fading, packets, and noise across all 24 sites. A frozen sitewise predictor trained on disjoint prior frames assigns $\alpha_H=0.05$ above the development median of $|\hat{M}|$ and $\alpha_L=0.01$ otherwise across both the baseline $\{9,12,15,18\}$~dB UL SNR permutation and controlled low-SNR sweeps $\gamma_{\mathrm{UL}}\in\{-2,0,2,4,6\}$~dB.
\end{enumerate}
All frames, traffic, channels, and deadlines are strictly paired across arms, reporting two-sided 95\% paired site-$t$ confidence intervals ($23$~dof).

\subsection{Isolating State Matching from Mode-Frequency Shift}
On the attribution cohort, the 1-bit semantic policy delivered $128.04$ additional unique bits/frame over public scheduling (95\% CI $[57.40,198.69]$).

\begin{figure*}[!t]
\centering
\includegraphics[width=\textwidth]{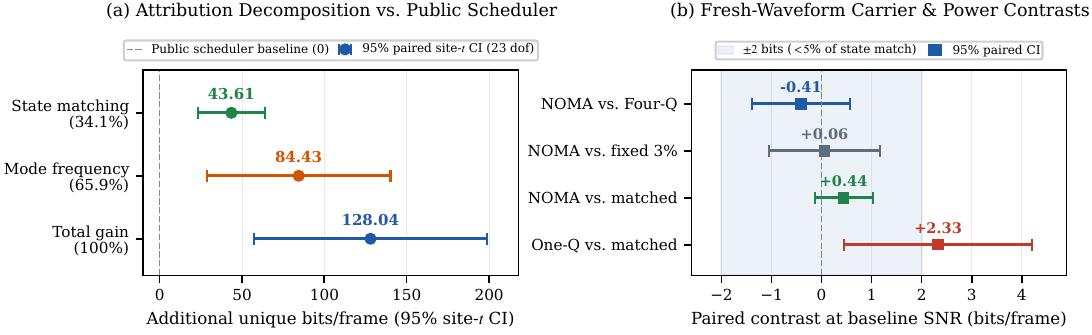}
\caption{Paired 24-site coded-link results (95\% site-$t$ CIs, $23$~dof, $6$~ms deadline). (a)~Attribution decomposition: $128.04 = 84.43$ (mode frequency, $65.9\%$) $+ 43.61$ (pure state matching, $34.1\%$). (b)~Fresh-waveform carrier and power contrasts at baseline SNR ($\{9,12,15,18\}$~dB), showing tight NOMA-CFL/Four-Q agreement ($-0.41$~$[-1.39,0.56]$~bits/frame) and One-Q signed flip sensitivity ($+2.33$ vs.\ matched quota).}
\label{fig:site24}
\end{figure*}

As decomposed in Fig.~\ref{fig:site24}(a), shifting marginal mode frequencies accounted for $84.43$~bits/frame ($95\%$ CI $[28.67,140.19]$, or $65.9\%$ of the total gain).

Matching each action to its own channel realization contributed the remaining $43.61$~bits/frame ($[23.16,64.06]$, or $34.1\%$; $43.73$~bits/frame for an orthogonal 1-RE control), with zero uplink differential.

Table~\ref{tab:norm} normalizes this $43.61$~bits/frame state-matching gain across five reference denominators. Fixed uplink traffic ($\le 11{,}328$~bits/frame) dominates the joint UL+DL denominator ($0.32\%$, versus $1.6\%$--$1.8\%$ of implied DL payload), while $24$~dB DL SNR compresses payoff volatility. On an independent 12-site, 768-frame causal diagnostic, the 1-bit encoder achieved $38.60$~bits/frame against $63.25$~bits/frame for an empirical-MI-matched hindsight benchmark ($61.0\%$ recovery) and $189.52$~bits/frame unrestricted ($20.4\%$).

\begin{table}[!t]
\centering
\caption{One-Bit State-Matching Gain Across Reference Denominators}
\label{tab:norm}
\footnotesize
\setlength{\tabcolsep}{3.8pt}
\renewcommand{\arraystretch}{1.06}
\begin{tabular}{lcc}
\toprule
\textbf{Reference Denominator (Cohort)} & \textbf{Ratio (bits/frame)} & \textbf{Share} \\
\midrule
MI-matched hindsight (12-site) & $38.60 / 63.25$ & $\mathbf{61.0\%}$ \\
Total scheduling gain (24-site) & $43.61 / 128.04$ & $34.1\%$ \\
Unrestricted oracle (12-site) & $38.60 / 189.52$ & $20.4\%$ \\
Implied DL ($\le 11{,}328$ UL excl.) & $43.61 / {\approx}2{,}482\text{--}2{,}750$ & ${\approx}1.6\text{--}1.8\%$ \\
Joint UL+DL (cross-cohort ref.) & $43.61 / {\approx}13{,}810$ & ${\approx}0.32\%$ \\
\bottomrule
\end{tabular}
\end{table}

\subsection{Carrier Tests on Long and Short Grants}

\subsubsection{One-Bit Standard Grants (\texorpdfstring{$n=3{,}108$}{n=3,108})}
On the fresh-waveform cohort ($\gamma_{\mathrm{UL}}\in\{9,12,15,18\}$~dB), adaptive overlay gained $128.68$~bits/frame ($[58.90,198.45]$) over public scheduling. All three carriers achieved identical first-attempt UL BLER ($2.355\%$) and zero UL service differential; Table~\ref{tab:tradeoff} contrasts their footprints. Adaptive NOMA-CFL minus Four-Q averaged $-0.41$~bits/frame (paired 95\% CI $[-1.39,0.56]$, within $3.2\%$ of the $43.61$-bit state-matching effect; TOST within $\pm 2$~bits gives $p=0.0013$), and direct GF(2) rank checks verified full message rank $1{,}416$ under 4-coordinate puncturing. In standalone $2{,}000$-block AWGN sweeps (Fig.~\ref{fig:fbl}(a)), Four-Q lowers report BER at the $0$~dB waterfall ($0.45\%$ vs.\ $4.05\%$ at $R_c=0.459$), whereas above $3$~dB both carriers record $0/2000$ errors (95\% Clopper--Pearson bound $0.18\%$). Table~\ref{tab:carriers} also confirms~\eqref{eq:signed_diff}: raw report BER ($0.787\%$ for One-Q vs.\ $0.224\%$ for NOMA-CFL) does not monotonically order joint payload because low-stake error flips can carry positive sign on finite samples.

\begin{table}[!t]
\centering
\caption{Matched Adaptive-Power Trial on Fresh Waveforms (Unique UL+DL Bits per Four-User Frame; Error Rates in \%)}
\label{tab:carriers}
\footnotesize
\setlength{\tabcolsep}{2.8pt}
\renewcommand{\arraystretch}{1.06}
\begin{tabular}{lcccc}
\toprule
\textbf{Carrier} & \textbf{Joint Payload} & \textbf{Report BER}$^{\mathrm{a}}$ & \textbf{DL BLER} & \textbf{1st UL BLER} \\
\midrule
NOMA-CFL & $13{,}809.78$ & $0.224$ & $7.191$ & $2.355$ \\
Four-Q & $13{,}810.19$ & $0.385$ & $7.169$ & $2.355$ \\
One-Q & $13{,}811.11$ & $0.787$ & $7.207$ & $2.355$ \\
\bottomrule
\multicolumn{5}{l}{\scriptsize $^{\mathrm{a}}$Conditional on an active report ($46.27\%$ activation rate).}
\end{tabular}
\end{table}

\begin{table}[!t]
\centering
\caption{One-Bit Carrier Footprint and Receiver Operations}
\label{tab:tradeoff}
\footnotesize
\setlength{\tabcolsep}{2.9pt}
\renewcommand{\arraystretch}{1.08}
\begin{tabular}{lccc}
\toprule
\textbf{Dimension} & \textbf{NOMA-CFL} & \textbf{Four-Q ($m$-Q)} & \textbf{One-Q} \\
\midrule
1-bit RE footprint & $64$~REs (ovl.) & $4$ Q-coords & $1$ Q-coord \\
Displaced data coordinates & $0$ & $4$ & $1$ \\
Peak RE energy ($\alpha=5\%$) & $1.308$ & $1.300$ & $3.699$ \\
BS report receiver & CRC-aided IC & $4$-tap MRC & $1$-tap demap \\
\bottomrule
\end{tabular}
\end{table}

\subsubsection{Strict-Energy Short-Grant AWGN Early-Decoding Boundary (\texorpdfstring{$n=512$}{n=512})}
To test Remark~\ref{rem:theta} without cross-term energy drift, we evaluated $2{,}000$ paired QPSK short-grant blocks per SNR across $4.5$--$8.0$~dB ($N_{\mathrm{RE}}=256, n=512, k=396$, 8-bit report, exact grant energy $256\pm 7.6\times 10^{-5}$, peak cap $1.43$). Walsh-H16 spreads the 8 bits across eight 16-RE chips in the first half-grant ($N_s=128,\alpha=0.10,E_r=12.8$, peak $1.424$) while compensating $\Delta E_{\mathrm{cross}}$ across the remaining 128 clean REs. Soft-decoded ML RM(32,8) ($d_{\min}=12$, peak $1.013$) places 32 quadrature or 16 dedicated QPSK control coordinates in the first half ($\theta=0.5$), inflating effective data code rate from $0.773$ to $0.825$. As shown in Fig.~\ref{fig:fbl}(b), strict pre-IC early decoding ($\theta=0.5$) traps Walsh-H16 below its $78.59\%$ interference ceiling ($64.85\%$ at $6.0$~dB, $70.65\%$ at $8.0$~dB), so early Quad./Ded.\ RM(32,8) overtakes it at $6.1$~dB and reaches $100.0\%$ by $8.0$~dB. Under modular post-IC decoding ($\theta=1$, pre-encoded UL-SCH), however, Walsh-H16 achieves $62.75\%$ vs.\ $25.90\%/26.90\%$ at $5.5$~dB and $87.45\%$ vs.\ $59.25\%/61.35\%$ at $6.0$~dB ($+28.20/+26.10$~pp, post-CRC report WER $0.23\%$), trailing only non-modular Joint LDPC $(512,404)$ ($98.25\%$ at $6.0$~dB).

\subsubsection{Strict-Energy 3-Tap Rayleigh Fading with Noisy LMMSE Estimation}
Finally, to test protocol-modular overlay under multipath estimation error, we evaluated $2{,}000$ paired short-grant blocks per SNR over $6$--$14$~dB on a 3-tap Rayleigh channel with noisy comb-2 LMMSE estimation (exact energy $256\pm 7.6\times 10^{-5}$, peak $\le 1.424$, Fig.~\ref{fig:fbl}(c)).

Modular Walsh-H16 strictly beats both Quad.\ and NR-like Ded.\ RM(32,8) controls at every SNR by $+5.30$ to $+11.35$~pp (paired McNemar Holm $p\le 4.6\times 10^{-26}$). Joint first-slot success reaches $54.75\%$ vs.\ $43.45\%/43.40\%$ at $10$~dB, $72.80\%$ vs.\ $62.70\%/63.25\%$ at $12$~dB, and $85.80\%$ vs.\ $78.65\%/78.80\%$ at $14$~dB. Decomposing Walsh-H16's unconditional report WER ($6.65\%$, $133/2000$ at $14$~dB) shows that $94.7\%$ ($126/133$) of report errors fall inside the $13.85\%$ ($277/2000$) CRC-failed data blocks where IC cannot run. Conditioned on data CRC pass ($1{,}723$ blocks), post-IC report WER is just $0.41\%$ ($7/1723$) at $14$~dB and $\le 0.91\%$ across $6$--$14$~dB, while Joint LDPC adds $2.20$--$3.05$~pp ($88.00\%$ at $14$~dB).

\subsection{Link-Adapted (\texorpdfstring{$\le 10\%$}{<=10\%} BLER) and Fixed-Rate Power Gating}

\begin{figure*}[!t]
\centering
\includegraphics[width=\textwidth]{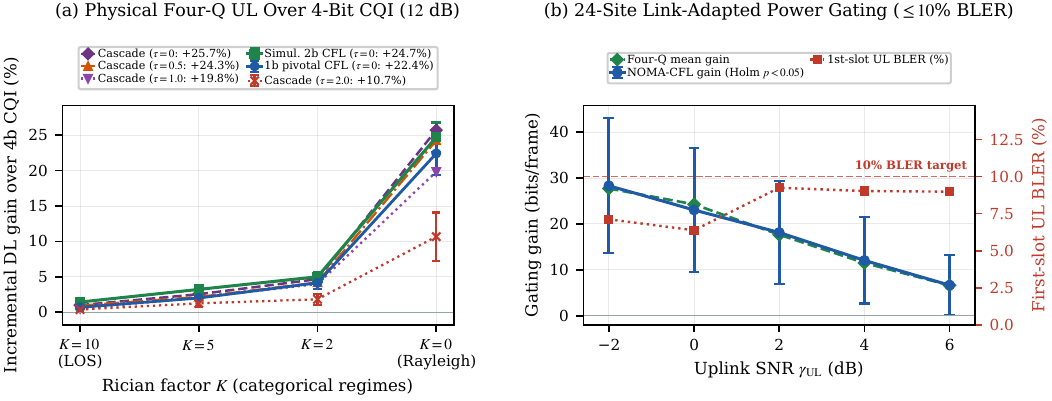}
\caption{Physical-layer regime validation. (a)~10-seed physical Four-Q UL ($12$~dB) Tier-4 incremental DL gain over 4-bit wideband CQI ($n=1{,}008$ QC-LDPC Chase-HARQ, $95\%$ seed-$t$ CIs) across categorical Rician factor $K$, comparing zero-turnaround simultaneous 2-bit and 1-bit CFL against sequential cascades ($\tau\in\{0,0.5,1.0,2.0\}$~ms). (b)~24-site link-adapted MCS power-gating gains ($\le 10\%$ pooled BLER target met at all five SNRs, $95\%$ site-$t$ CIs).}
\label{fig:regimes}
\end{figure*}

At the $\{9,12,15,18\}$~dB baseline permutation, adaptive overlay gains $+0.44$~bits/frame over matched quota ($95\%$ CI $[-0.13,1.02]$) because $p_{\mathrm{flip}}(X)\approx 0$ above the coding waterfall. Under a fixed-rate stress sweep ($R_c=0.4556$), adaptive gating reaches $+24.79$~bits/frame at $0$~dB (Holm $p=0.0099$) while first-attempt UL BLER rises to $86.81\%$.

To verify Proposition~\ref{prop:gate} strictly inside the standard $\le 10\%$ BLER regime, we calibrated the highest candidate UL payload $K_{\mathrm{info}}\in\{160,240,480,672,960\}$ achieving $\le 8.5\%$ first-slot UL BLER on 200 disjoint calibration frames per SNR across $\{-2,0,2,4,6\}$~dB. Code rates below the $1/5$ Base Graph~2 mother rate use circular-buffer repetition and soft-LLR combining per 3GPP TS~38.212 Sec.~5.4.2.1~\cite{ref24}. Evaluating the frozen gating policy on the 24-site waveforms (Table~\ref{tab:low_ul} and Fig.~\ref{fig:regimes}(b)) keeps pooled first-slot UL BLER ($6.38\%$--$9.33\%$) and DL BLER ($7.27\%$--$8.34\%$) safely below $10\%$ at every SNR. Adaptive NOMA-CFL delivers Holm-significant paired gains across all five SNRs, from $+28.31$~bits/frame at $-2$~dB to $+6.64$ at $6$~dB (Holm $p\in[0.0029,0.0470]$). Although Four-Q attains similar mean gains ($+27.71$ to $+6.61$~bits/frame), concentrating $E_r$ onto 4 tones across the 444-tone 3-tap channel incurs $1.29\times$--$1.59\times$ larger site-level standard error at $-2$ to $2$~dB ($\mathrm{SE}=11.27$ vs.\ $7.10$~bits/frame at $-2$~dB), yielding marginal Holm $p=0.0493$--$0.0595$ and demonstrating NOMA-CFL's 64-tone frequency-diversity stabilization.

\begin{table}[!t]
\centering
\caption{24-Site Link-Adapted MCS Power Gating ($\le 10\%$ Pooled BLER Target Met at All 5 SNRs, $23$~dof)}
\label{tab:low_ul}
\scriptsize
\setlength{\tabcolsep}{1.0pt}
\renewcommand{\arraystretch}{1.08}
\begin{tabular}{cccccc}
\toprule
\textbf{SNR / $K$} & \textbf{NOMA Gain [95\% CI]} & \textbf{UL} & \textbf{NOMA} & \textbf{Four-Q Gain [95\% CI]} & \textbf{Four-Q} \\
\textbf{(dB / b)} & \textbf{(bits/frame)} & \textbf{BLER} & \textbf{Holm $p$} & \textbf{(bits/frame)} & \textbf{Holm $p$} \\
\midrule
$-2$ / 160 & $+28.31$ $[13.63,42.99]$ & $7.12\%$ & $0.0029$ & $+27.71$ $[4.40,51.02]$ & $0.0595$ \\
$\phantom{-}0$ / 240 & $+23.02$ $[\phantom{0}9.46,36.59]$ & $6.38\%$ & $0.0075$ & $+24.25$ $[5.31,43.19]$ & $0.0574$ \\
$\phantom{-}2$ / 480 & $+18.12$ $[\phantom{0}6.83,29.40]$ & $9.24\%$ & $0.0089$ & $+17.64$ $[3.06,32.22]$ & $0.0595$ \\
$\phantom{-}4$ / 672 & $+12.04$ $[\phantom{0}2.66,21.41]$ & $9.03\%$ & $0.0282$ & $+11.48$ $[3.04,19.92]$ & $0.0493$ \\
$\phantom{-}6$ / 960 & $+\phantom{0}6.64$ $[\phantom{0}0.10,13.19]$ & $8.98\%$ & $0.0470$ & $+\phantom{0}6.61$ $[0.60,12.63]$ & $0.0595$ \\
\bottomrule
\end{tabular}
\end{table}

\subsection{Common CQI: 24-Site Variance Collapse and Physical Tier-4 Crossover}
\label{sec:cqi_eval}
On the 24 UMi/UMa NLOS sites ($\gamma_{\mathrm{DL}}=24$~dB), supplying 4 error-free wideband CQI bits/UE leaves the frozen 1-bit report with $+4.54$~bits/frame ($95\%$ CI $[-1.17,10.26]$, $1.52\%$ switches; $-7.32$~$[-19.29,4.65]$ under equiprobable CQI quantization), since CQI already predicts the frozen bit with $82.1\%$ accuracy. Retraining a causal 1-bit ridge encoder on CQI residuals lowers CQI predictability to $51.4\%$ yet yields $-2.72$~bits/frame ($[-13.98,8.54]$, $3.41\%$ switches; DL BLER $5.33\%$ with CQI vs.\ $5.46\%$ augmented).

Out-of-sample variance accounting on the held 24-site frames explains this saturation via Lemma~\ref{lem:sqrtr} and Proposition~\ref{prop:xor}. Before CQI, the designated terminal's six scalar probes~\eqref{eq:features} explain $7.13\%$ ($95\%$ CI $[3.14\%,11.12\%]$, $p=0.0012$) of $\Var(Z)$. Once 4-bit CQI absorbs $14.14\%$ ($[7.94\%,20.34\%]$) of $\Var(Z)$---capturing single-user $d^\star=1$ path-loss and shadowing main effects---that terminal's residual $R^2$ collapses $6.2\times$ to $1.16\%$ ($[0.16\%,2.16\%]$), capping a noiseless 1-bit probe at $+3.59$~$[-6.82,14.00]$~bits/frame vs.\ $+89.94$~bits/frame full-CSI hindsight. Pooling scalar probes~\eqref{eq:features} across all four terminals still yields $0.92\%$ residual $R^2$, because residual collisions at $24$~dB depend on coherent relative phases ($d^\star\ge 2$) rather than beam powers.

{\looseness=1 We next evaluate coherent directional feedback over physical coded uplinks on top of 4-bit/UE wideband CQI across Rician scattering regimes $K\in\{10,5,2,0\}$, as plotted in Fig.~\ref{fig:regimes}(a).\par}

Across 10 seeds of a four-port preset-DFT cohort ($16$~dB DL, $n=1{,}008$ QC-LDPC with 2-slot Chase-HARQ, $400$ train / $300$ test frames/seed), every report bit traverses a physical Four-Q UL link at $12$~dB (or stressed at $2$~dB). At LOS-dominated $K=10$ ($\sigma_Z=430.4$~bits), 4-bit CQI ($+0.01\%$) and semantic add-ons ($<1\%$) are negligible because residual payoff variance is small. As multipath scattering deepens ($\sigma_Z$ rising from $728.5$ to $1{,}650.8$~bits), additional 4-bit norm CQI remains flat ($+0.81\%$ at $K=0$, $p=0.35$). By contrast, physical Four-Q 1-bit CFL at $12$~dB ($0/3000$ bit errors, $1.93\%$ UL BLER, UL cost $-0.34$~bits) adds $+1.99\%$ ($K=5$), $+4.14\%$ ($K=2$), and $+22.42\%$ ($[19.42,25.41]$, $+381.6$~bits/frame, $p=4.0\times 10^{-8}$) at Rayleigh $K=0$, retaining $+22.52\%$ total DL gain even at $2$~dB UL SNR ($1.40\%$ report BER, $74.0\%$ UL BLER). Crucially, consistent with Proposition~\ref{prop:xor}(a) for $d^\star=2$ residual interactions, a \emph{zero-turnaround simultaneous 2-bit distributed CFL} achieves $+24.73\%$ ($[22.66,26.79]$) incremental gain over 4-bit CQI---capturing $96\%$ of an ideal $\tau=0$~ms sequential cascade ($+25.72\%$) while strictly outperforming sequential cascades at every realistic FDD turnaround delay $\tau\in\{0.5,1.0,2.0\}$~ms ($+24.25\%$, $+19.82\%$, and $+10.67\%$).

\section{Conclusion}
\label{sec:conc}
Linking our information-theoretic frontier (\emph{What}), legacy-CQI multiuser regimes (\emph{When}), and 3GPP-modular carrier design (\emph{How}) resolves when minimal semantic CSI genuinely improves deadline-constrained MU-MIMO. Holding layout frequencies fixed isolates true state matching ($43.61$ of $128.04$~bits/frame across 24 TR~38.901 sites), while the universal $\Theta(r^{d^\star/2})$ ANOVA scaling law unifies pivotal single-terminal concentration ($d^\star=1$) before common CQI with equal-split multi-terminal reporting ($d^\star\ge 2$) afterward---explaining both the $6.2\times$ collapse of phase-blind probes at $24$~dB ($R^2\!: 7.13\%\to 1.16\%$) and why zero-turnaround simultaneous 2-bit reporting ($+24.73\%$ over 4-bit CQI) beats sequential cascades for all FDD turnarounds $\tau\ge 0.5$~ms. Physically, link-adapted power gating ($\le 10\%$ BLER) yields Holm-significant NOMA gains up to $+28.31$~bits/frame with $1.3\times$--$1.6\times$ lower site-level variance than 4-tone puncturing, and strict-energy ($E=256$) short-grant tests delineate three crisp carrier regimes: early orthogonal RM(32,8) ($\theta<1$), unpunctured Walsh-H16 overlay ($+5.30$--$11.35$~pp in 3-tap fading, $0.41\%$ post-IC report WER at $14$~dB) for 3GPP-modular pre-encoded transport blocks ($\theta=1$), and joint LDPC coding where unified encoding is permitted.

\appendices

\section{Proof of \texorpdfstring{Theorem~\ref{thm:frontier}}{Theorem 2}}
\label{app:thm2}
By Proposition~\ref{prop:cov}, $\E_s[D_A-D_{A'}]$ depends on $P_{A\mid X,s}$ solely through $k_a(\mathbf{m})\triangleq\Prob(A=a\mid\mathbf{M}=\mathbf{m},s)$. Since $\mathbf{M}$ is measurable with respect to $(X,s)$, DPI gives $I(\mathbf{M};A\mid s)\le I(X;A\mid s)\le r$, while drawing $A\sim\mathbf{k}(\mathbf{M})$ achieves $I(X;A\mid s)=\E_s[\DKL(\mathbf{k}(\mathbf{M})\|\mathbf{p})]$, proving~\eqref{eq:vs_def} and~\eqref{eq:vs_dual}.

For any $r>0$, the constant kernel $\mathbf{k}(\mathbf{M})\equiv\mathbf{p}$ satisfies $\E_s[\mathbf{k}]=\mathbf{p}$ and $\E_s[\DKL(\mathbf{p}\|\mathbf{p})]=0<r$, so Slater's condition and strict convexity of $\DKL(\cdot\|\mathbf{p})$ guarantee strong duality. With multipliers $\xi>0$, $\mathbf{b}\in\mathbb{R}^K$, and $\lambda(\mathbf{M})$, the Lagrangian is
\begin{align}
\mathcal{L}(\mathbf{k},\mathbf{b},\xi,\lambda) &= \E_s\!\left[\sum_{a=0}^{K-1}(k_a-p_a)(M_a-b_a)\right] \nonumber\\
&\quad - \xi\!\left(\E_s\!\left[\sum_{a=0}^{K-1}k_a\log\frac{k_a}{p_a}\right] - r\right) \nonumber\\
&\quad - \E_s\!\left[\lambda(\mathbf{M})\!\left(\sum_{a=0}^{K-1}k_a - 1\right)\right].
\label{eq:lagrangian}
\end{align}
Setting the Fr\'{e}chet derivative with respect to $k_a(\mathbf{M})$ to zero gives
\begin{equation}
M_a - b_a - \xi\left(\log\frac{k_a(\mathbf{M})}{p_a} + 1\right) - \lambda(\mathbf{M}) = 0.
\label{eq:frechet}
\end{equation}
Exponentiating and normalizing over $a\in\mathcal{A}$ yields~\eqref{eq:gibbs}, with almost-sure uniqueness from strict convexity of $\DKL$. \hfill$\IEEEQED$

\section{Proofs of \texorpdfstring{Lemma~\ref{lem:sqrtr}, Theorem~\ref{thm:multiterm}, and Propositions~\ref{prop:anova}--\ref{prop:xor}}{Lemma 1, Theorem 3, and Propositions 2--3}}
\label{app:lem1}
\emph{Proof of Lemma~\ref{lem:sqrtr}:} Concavity and monotonicity follow from convexity of $\DKL(\mathbf{k}\|\mathbf{p})$ and linearity of~\eqref{eq:vs_def}; since $I(\mathbf{M};A\mid s)\le H(\mathbf{p})$, saturation holds at $r=H(\mathbf{p})$. If $\sigma_{\mathrm{eff}}^2(\mathbf{p})=0$, then $M_a-\bar{M}_{\mathbf{p}}$ is constant a.s.\ and $V_s\equiv 0$. Otherwise, assume $\sigma_{\mathrm{eff}}^2(\mathbf{p})>0$, $\|\mathbf{M}\|_\infty\le D_{\max}$, and $\mathbf{p}\in\mathrm{int}(\Delta_{K-1})$, and define centered payoffs $\tilde{M}_a\triangleq(M_a-\bar{M}_{\mathbf{p}})-\E_s[M_a-\bar{M}_{\mathbf{p}}]$ ($|\tilde{M}_a|\le 4D_{\max}$).

\emph{Lower bound:} For $4\varepsilon D_{\max}\le 1/2$, the perturbed kernel $k_a(\mathbf{M})=p_a(1+\varepsilon\tilde{M}_a)\in[p_a/2,3p_a/2]$ satisfies $\sum_a k_a=1$ and $\E_s[k_a]=p_a$. Applying $x\log x\le(x-1)+\frac{1}{2}(x-1)^2+C_1|x-1|^3$ on $[1/2,3/2]$ yields $\E_s[\DKL(\mathbf{k}\|\mathbf{p})]\le\frac{1}{2}\varepsilon^2\sigma_{\mathrm{eff}}^2(\mathbf{p})+C_2\varepsilon^3$. Choosing $\varepsilon=\sqrt{2r/\sigma_{\mathrm{eff}}^2(\mathbf{p})}-C_3 r$ enforces the rate constraint and gives $V_s(\mathbf{p},r)\ge\sqrt{2r\sigma_{\mathrm{eff}}^2(\mathbf{p})}-O(r)$.

\emph{Matching upper bound:} Fix gauge $b_0\equiv 0$, write $\tilde{\mathbf{b}}=(b_1,\dots,b_{K-1})^T$ and $\beta=1/\xi>0$, and define $F_a(\beta,\tilde{\mathbf{b}})\triangleq\E_s[k_a^\star(\mathbf{M};\beta,\tilde{\mathbf{b}})]-p_a$ ($a=1,\dots,K-1$). Because $F(0,\tilde{\mathbf{b}})\equiv\mathbf{0}$ and $F$ is real-analytic under bounded payoffs, the smooth quotient $G(\beta,\tilde{\mathbf{b}})\triangleq F(\beta,\tilde{\mathbf{b}})/\beta$ ($\beta\neq 0$) extends smoothly to $G(0,\tilde{\mathbf{b}})=\partial_\beta F|_{(0,\tilde{\mathbf{b}})}$, with $G_a(0,\tilde{\mathbf{b}})=p_a(\E_s[M_a-\bar{M}_{\mathbf{p}}]-(b_a-\sum_{j=1}^{K-1}p_j b_j))$. Solving $G(0,\tilde{\mathbf{b}}(0))=\mathbf{0}$ uniquely gives $b_a(0)=\E_s[M_a-M_0]$. Its Jacobian at $(0,\tilde{\mathbf{b}}(0))$ is $-J$ with $J_{ac}=p_a\delta_{ac}-p_a p_c$; for any $\mathbf{v}\neq\mathbf{0}$ (setting $v_0=0$ and $\bar{v}=\sum_{a=1}^{K-1}p_a v_a$), $\mathbf{v}^T J\mathbf{v}=p_0\bar{v}^2+\sum_{a=1}^{K-1}p_a(v_a-\bar{v})^2>0$, so $-J\prec 0$ is invertible. By the Implicit Function Theorem, $\tilde{\mathbf{b}}(\beta)=\tilde{\mathbf{b}}(0)+O(\beta)$ is $C^\infty$ near $\beta=0$, yielding $r(\beta)=\frac{1}{2}\beta^2\sigma_{\mathrm{eff}}^2(\mathbf{p})+O(\beta^3)$ and $V_s(\mathbf{p},r(\beta))=\beta\sigma_{\mathrm{eff}}^2(\mathbf{p})+O(\beta^2)$, whence $V_s(\mathbf{p},r)\le\sqrt{2r\sigma_{\mathrm{eff}}^2(\mathbf{p})}+O(r)$. \hfill$\IEEEQED$

\emph{Proof of Theorem~\ref{thm:multiterm}:} By the Markov chain $X\to\mathbf{B}\to A$, $I(X;A\mid s)\le I(X;\mathbf{B}\mid s)$. Using $B_u\perp(X_{-u},B_{-u})\mid(X_u,s)$, the chain rule gives
\begin{align}
I(X;\mathbf{B}\mid s) &= \sum_{u=1}^U\!\big[H(B_u|B_{<u},s) - H(B_u|X,B_{<u},s)\big] \nonumber\\
&= \sum_{u=1}^U\!\big[H(B_u|s)\!-\!I(B_u;B_{<u}|s)\!-\!H(B_u|X_u,s)\big] \nonumber\\
&= \sum_{u=1}^U I(X_u;B_u|s) - I_{\mathrm{red}}(\mathbf{B};s) \nonumber\\
&\le \sum_{u=1}^U r_u - I_{\mathrm{red}}(\mathbf{B};s).
\label{eq:chain_mt}
\end{align}
Combining~\eqref{eq:chain_mt} with $I(X;A\mid s)\le H(\mathbf{p})$ and monotonicity of $V_s(\mathbf{p},\cdot)$ proves~\eqref{eq:mt_bound}--\eqref{eq:delta_dec}. \hfill$\IEEEQED$

\emph{Proof of Proposition~\ref{prop:anova}:} Let $\hat{M}(\mathbf{B})=\E_s[M(X)\mid\mathbf{B},s]$. Conditional independence of $(X_u,B_u)$ across $u$ projects~\eqref{eq:anova_decomp} onto $\hat{M}(\mathbf{B})-\E_s[M]=\sum_{u=1}^U\hat{f}_u(B_u)+\sum_{|T|\ge 2}\hat{f}_T(B_T)$, where $\hat{f}_u(B_u)=\E_s[f_u(X_u)\mid B_u]$ and $\hat{f}_T(B_T)=\int f_T(x_T)\prod_{u\in T}\mathrm{d}(P_{X_u\mid B_u}-P_{X_u})$. For $|T|\ge 2$, Pinsker's inequality, Jensen's inequality, and independence yield $\E_s|\hat{f}_T(B_T)|\le\|f_T\|_\infty\prod_{u\in T}\sqrt{2r_u}=O(r^{|T|/2})=O(r)$.

For main effects ($|T|=1$), set $\tau(r)\triangleq r^{1/3}$ and define the low-KL event $\mathcal{G}_u\triangleq\{b_u : D_u(b_u)\triangleq\DKL(P_{X_u\mid B_u=b_u}\|P_{X_u})\le\tau(r)\}$. Markov's inequality gives $\Prob(\mathcal{G}_u^c)\le r_u/\tau(r)=O(r^{2/3})$, bounding the complement's payoff contribution by $2D_{\max}r_u/\tau(r)=o(\sqrt{r})$. Whenever $\Var_s(f_u)>0$, $|\hat{f}_u(b_u)|\le 2D_{\max}\sqrt{2\tau(r)}\to 0$ uniformly on $\mathcal{G}_u$. Setting $\tilde{f}_u(B_u)\triangleq\hat{f}_u(B_u)\Ind\{\mathcal{G}_u\}$ and applying the Donsker--Varadhan bound $D_u(b_u)\ge\eta_u\hat{f}_u(b_u)-\ln\E_s[e^{\eta_u f_u}]$ with $\eta_u=\hat{f}_u(b_u)/((1+\varepsilon_r)\Var_s(f_u))$ ($\varepsilon_r=O(\sqrt{\tau(r)})\to 0$) yields $\E_s[\tilde{f}_u(B_u)^2]\le 2(1+\varepsilon_r)r_u\Var_s(f_u)$. Independence across $u$ and Cauchy--Schwarz with $\Var_s(k_1(\mathbf{B}))\le p(1-p)$ then give
\begin{equation*}
\E_s\!\left[(k_1(\mathbf{B})-p)\sum_{u=1}^U\tilde{f}_u(B_u)\right]\!\le\!\sqrt{2r\sum_{u=1}^U\lambda_u\sigma_{\mathrm{eff},u}^2(p)}\!+\!o(\sqrt{r}),
\end{equation*}
proving~\eqref{eq:anova_ub}. Maximizing over the simplex and applying Lemma~\ref{lem:sqrtr} on $u^\star=\arg\max_u\sigma_{\mathrm{eff},u}^2(p)$ establishes~\eqref{eq:pivotal_opt}. \hfill$\IEEEQED$

\emph{Proof of Proposition~\ref{prop:xor}:} (a)~Under independent $(X_u,B_u)$ given $s$, the projected ANOVA components $\hat{f}_T(B_T)\triangleq\E_s[f_T(X_T)\mid B_T]$ satisfy $\E_s[\hat{f}_T(B_T)\mid B_{T\setminus\{u\}}]=0$ for every $u\in T$, making $\{\hat{f}_T(B_T)\}_{T\subseteq\{1,\dots,U\}}$ mutually orthogonal in $L^2(P_{\mathbf{B}\mid s})$. For $|T|=d\ge d^\star$, bounding $|\hat{f}_T(B_T)|\le\|f_T\|_\infty\prod_{u\in T}2\|P_{X_u\mid B_u}-P_{X_u}\|_{\mathrm{TV}}$, squaring across independent $B_u$, and applying Pinsker's inequality ($4\|P-Q\|_{\mathrm{TV}}^2\le 2\DKL(P\|Q)$) together with AM--GM under $\sum_{u\in T}r_u\le r$ give
\begin{equation*}
\Var_s(\hat{f}_T(B_T)) \le \|f_T\|_\infty^2\!\prod_{u\in T}(2r_u) \le \|f_T\|_\infty^2\!\left(\frac{2r}{d}\right)^{\!d}.
\end{equation*}
Applying Cauchy--Schwarz over the mutually orthogonal terms $|T|\ge d^\star$ gives
\begin{align*}
\E_s\!\big[(k_1(\mathbf{B})-p)\hat{M}(\mathbf{B})\big] &\le \sqrt{p(1-p)\!\sum_{|T|\ge d^\star}\!\Var_s(\hat{f}_T(B_T))} \\
&= O(r^{d^\star/2}).
\end{align*}

For achievability, pick an active minimal subset $|T^\star|=d^\star$ with $\Var_s(f_{T^\star})>0$. Because the algebraic tensor product of bounded zero-mean spaces $\bigotimes_{u\in T^\star}L_0^\infty(P_{X_u\mid s})$ is $L^2$-dense in the zero-marginal ANOVA subspace on $T^\star$, there exist bounded zero-mean unit-variance functions $h_u(X_u)$ ($u\in T^\star$) with $\mu_{T^\star}\triangleq\E_s[f_{T^\star}(X_{T^\star})\prod_{u\in T^\star}h_u(X_u)]>0$. Set $B_u\equiv 0$ for $u\notin T^\star$ and $\Prob(B_u=1\mid X_u)=\frac{1}{2}(1+\delta h_u(X_u))$ for $u\in T^\star$, choosing $\delta=\sqrt{r/d^\star}$ with $r>0$ small enough that $\delta\max_{u\in T^\star}\|h_u\|_\infty\le 1/2$. Since $\DKL(\mathrm{Bern}(\frac{1+\epsilon}{2})\|\mathrm{Bern}(\frac{1}{2}))\le\frac{2}{3}\epsilon^2$ for $|\epsilon|\le 1/2$, each $u\in T^\star$ satisfies $I(X_u;B_u\mid s)\le\frac{2}{3}\delta^2\E_s[h_u^2]=\frac{2r}{3d^\star}<r/d^\star$. Define the randomized BS fusion kernel
\begin{equation*}
k_1(\mathbf{B}) \triangleq p + \min(p,1-p)\!\prod_{u\in T^\star}(2B_u - 1) \in [0,1].
\end{equation*}
{\looseness=1 Independence across the active terminals and $\E_s[2B_u-1]=\delta\E_s[h_u]=0$ enforce the exact target layout-selection marginal $\E_s[k_1(\mathbf{B})]=p$ at every interior operating point $p\in(0,1)$.\par}

Moreover, zero-marginal ANOVA orthogonality annihilates every non-target interaction subset $T\neq T^\star$.

Specifically, $\E_s[f_T(X_T)\prod_{u\in T^\star}h_u(X_u)]=0$ isolates the active subset $T^\star$ and yields the matching lower bound
\begin{align*}
\E_s\big[(k_1(\mathbf{B})-p)M\big] &= \min(p,1-p)\,\mu_{T^\star}\delta^{d^\star} \\
&= \Theta(r^{d^\star/2}).
\end{align*}

(b)~For uniform $X_u\in\{\pm 1\}$ and $Z_u\triangleq|\E[X_u\mid B_u]|\in[0,1]$, convexity of $\phi(z)\triangleq 1-h_2((1-z)/2)$ gives $r_u\ge I(X_u;B_u)=\E[\phi(Z_u)]\ge\phi(\E[Z_u])$, so $\E[Z_u]\le\rho(r_u)$ with equality for $\mathrm{BSC}(h_2^{-1}(1-r_u))$. Any $p=1/2$ kernel $k_1(\mathbf{B})\in[0,1]$ satisfies
\begin{align*}
\E\!\big[(k_1(\mathbf{B})-\tfrac{1}{2})M\big] &\le \tfrac{1}{2}\E|\hat{M}(\mathbf{B})| \\
&= \frac{g}{2}\prod_{u=1}^U\E[Z_u] \le \frac{g}{2}\prod_{u=1}^U\rho(r_u).
\end{align*}
Equality holds for independent BSCs with parity fusion, and the product is uniquely maximized at $r_u=r/U$ since $\frac{\mathrm{d}}{\mathrm{d}r}\ln\rho(r)=\frac{\ln 2}{\rho(r)\mathrm{artanh}(\rho(r))}$ strictly decreases on $(0,1]$. \hfill$\IEEEQED$

\section{Proofs of \texorpdfstring{Theorem~\ref{thm:equiv} and Proposition~\ref{prop:gate}}{Theorem 4 and Proposition 6}}
\label{app:thm4}
\emph{Proof of Theorem~\ref{thm:equiv}:} Under $(A_N,A_Q)\perp Z\mid(X,s)$, the tower property gives
\begin{align}
\big|\E_s[(A_N - A_Q)Z]\big| &= \big|\E_s\big[\E[A_N - A_Q\mid X,s]\,M\big]\big| \nonumber\\
&\le \E_s\big[|M|\Prob(A_N\neq A_Q\mid X,s)\big].
\label{eq:tower}
\end{align}
Combining~\eqref{eq:tower} with~\eqref{eq:ul_exp} and~\eqref{eq:signed_diff} yields~\eqref{eq:thm4_bound}. Under~\eqref{eq:fbl_margins}, surrogate first-slot BLERs satisfy $\varepsilon_{\mathrm{UL},i}^{(1)}\in[0,\eta]$. Since $\Phi(\varepsilon_1,\varepsilon_2)=2-2\varepsilon_1+\varepsilon_1^2-\varepsilon_1\varepsilon_2\in[2-3\varepsilon_1+\varepsilon_1^2,\,2]$ and $2-3x+x^2$ decreases on $[0,1/2]$, we have $2-3\eta+\eta^2\le\Phi_i\le 2$, proving~\eqref{eq:phi_gap} (and $2\eta+(C-1)\eta^2$ when $\varepsilon_{\mathrm{UL},i}^{(2)}\le C\eta$). \hfill$\IEEEQED$

\emph{Proof of Proposition~\ref{prop:gate}:} Under $(A_H,A_L)\perp Z\mid(X,s,\mathrm{active})$, \eqref{eq:dx} implies $|d(X)|\le|M|p_{\mathrm{flip}}(X)+|\delta_U(X)|$. Because any $g(X)\in[0,1]$ with $\E_c[g]=q$ satisfies $\Var_c(g)\le q(1-q)$ and $|g-q|\le\max(q,1-q)$ a.s., Cauchy--Schwarz and H\"{o}lder's inequality yield~\eqref{eq:prop6}. Choosing quantile $c_q$ with $\Prob_c(d>c_q)\le q\le\Prob_c(d\ge c_q)$ and $g^\star(X)=\Ind\{d>c_q\}+\theta_q\Ind\{d=c_q\}$ gives $(g^\star-g)(d-c_q)\ge 0$ and $\E_c[g^\star-g]=0$, proving optimality. Finally, $\Cov_c(g^\star,d)=\E_c[(g^\star-q)(d-c_q)]$ has nonnegative integrand that is strictly positive on $\{d\neq c_q\}$ for $0<q<1$, which has positive probability iff $d(X)$ is nonconstant a.s. \hfill$\IEEEQED$

\section*{Acknowledgment}
AI tools (Gemini and OpenAI Codex) assisted with language editing, auxiliary scripting, and \LaTeX\ formatting. All technical content, proofs, and results were reviewed and verified by the author, who assumes full responsibility for the manuscript.

\end{document}